%% file: preprint.tex
\documentclass[sigconf,nonacm]{acmart}

\usepackage{fancyvrb}
\usepackage{needspace}
\usepackage{booktabs}
\usepackage{array}

\usepackage{listings}
\usepackage{multirow}
\usepackage{algorithm}
\usepackage[noend]{algpseudocode}

\renewcommand\footnotetextcopyrightpermission[1]{}
\newcommand{\sys}{\textsc{SpecDB}}
\newcommand{\bench}{\textsc{SpecBench}}
\newcommand{\prog}{\textsc{SpecProgram}}
\newtheorem{example}{Example}
\newtheorem{definition}{Definition}
\newtheorem{theorem}{Theorem}

\newenvironment{proofsketch}{\begin{proof}[Proof sketch]}{\end{proof}}

\begin{document}

\title{\sys: Assessing the Faithfulness of Database Writes}

\author{Yueting Chen}
\affiliation{%
  \institution{Seattle University}
  \city{Seattle}
  \country{USA}
}
\email{ychen24@seattleu.edu}

\author{Belina Zhu}
\affiliation{%
  \institution{University of Toronto}
  \city{Toronto}
  \country{Canada}
}
\email{belina.zhu@mail.utoronto.ca}

\author{Nick Koudas}
\affiliation{%
  \institution{University of Toronto}
  \city{Toronto}
  \country{Canada}
}
\email{koudas@cs.toronto.edu}

\author{Divesh Srivastava}
\affiliation{%
  \institution{AT\&T Labs}
  \city{Bedminster}
  \country{USA}
}
\email{divesh@research.att.com}

\author{Xiaohui Yu}
\affiliation{%
  \institution{York University}
  \city{Toronto}
  \country{Canada}
}
\email{xhyu@yorku.ca}

\renewcommand{\shortauthors}{Chen et al.}
\date{}

\begin{abstract}
Text-to-SQL lets users interact with databases in natural
language. Large language models (LLMs) have advanced this capability.
Research has largely focused on read queries. Writes can change the
given database instance, so translation errors can affect later requests and
applications. We study whether generated SQL produces the requested
database state on every instance satisfying the schema. We consider
inserts, updates, deletes, and ordered programs that combine them.
To solve the task, we propose \sys{}, a checker placed between the
text-to-SQL model and the DBMS. Given the request and schema, the contract extractor
produces a contract that describes which data to change and how to change it.
We then parse the candidate SQL into the same contract representation and compare the two contracts symbolically.
By reasoning about possible rows, we can identify differences
that execution on the given database instance may miss. We further extend this
comparison to programs, and use symbolic checking
with limited rows for additional cases. Comparisons that remain undecided
pass to execution checks or an LLM judge. To evaluate \sys{}, we construct
\bench{} for single writes and \prog{} for ordered programs.
With the reference contract, \sys{} detects every candidate
labeled unfaithful on both benchmarks. End to end, it reduces misses by
56--100\% compared with execution using the same constructed instances.
\end{abstract}

\maketitle

\input{sections/1_introduction}
\input{sections/2_problem}
\input{sections/3_system}
\input{sections/4_experiments}
\input{sections/5_related_work}
\input{sections/6_conclusion}

\newcommand{\showURL}[1]{\unskip}
\newcommand{\showDOI}[1]{\unskip}
\bibliographystyle{ACM-Reference-Format}
\begingroup
\let\originalbibitem\bibitem
\RenewDocumentCommand{\bibitem}{o m}{%
  \ifboolexpr{test {\ifstrequal{#2}{specdb_technical_report}} or test {\ifstrequal{#2}{specdb_repository}}}%
    {\renewcommand{\showURL}[1]{##1}}%
    {\renewcommand{\showURL}[1]{\unskip}}%
  \IfNoValueTF{#1}{\originalbibitem{#2}}{\originalbibitem[#1]{#2}}}
\bibliography{references}
\endgroup

\appendix
\input{sections/A_appendix}

\end{document}

%% file: sections/1_introduction.tex
\section{Introduction}

Text-to-SQL translates natural-language requests into SQL statements,
allowing users to interact with relational databases without writing SQL
themselves. Large language models (LLMs) improve this
translation by interpreting requests alongside database schemas, using
techniques such as decomposed prompting and example
selection~\cite{pourreza2023din,gao2023text}. Commercial analytics
services such as Snowflake Cortex Analyst use
text-to-SQL~\cite{cortex_analyst}. Research has largely focused on read
queries, with Spider and BIRD evaluating \texttt{SELECT} statements
across schemas~\cite{yu2018spider,li2023can}. Applications also use writes
to insert, update, and delete rows. For example, online transaction
processing (OLTP) uses writes to increment account balances.
Text-to-SQL models can also generate these writes from natural-language
requests. Since writes change the given database instance,
translation errors can affect later requests and applications.
A generated write may execute successfully while changing rows or values
the user did not intend. This motivates checking generated SQL for unintended changes
before execution.

\input{figures/fig_motivation_oneline}

We study whether generated SQL statements actually implement the database change
requested by the user.
Figure~\ref{fig:motivation} illustrates a request to give active sales
employees a 10\% salary raise. The candidate \texttt{UPDATE} omits the
\texttt{active} condition and can also raise the salary of inactive sales
employees, even though it executes successfully. If the database has no inactive
sales employees, both writes produce the same resulting database instance.
Execution on the given database instance can miss the omitted condition.

We call a write query \emph{faithful} when it produces
the expected database instance per request on every instance satisfying the schema, and \emph{unfaithful}
when the resulting database instance differs on at least one such instance. Faithfulness requires
both performing the requested changes and preserving the remaining data.
Different SQL statements can therefore be faithful to the same request.
We study common write statements, including update, insert and delete. Among them, we specifically discuss one type of updates whose row selection and
changes depend only on each row's existing values and statement constants.
We call these \emph{row-local writes}. Examples include
updates by key in standard OLTP benchmarks~\cite{pgbench,sysbench_oltp}.
Each row's change can be analyzed independently, allowing us to compare
the requested and generated changes one row at a time.

To perform this comparison before execution, we propose \sys{},
a faithfulness checker that operates between the text-to-SQL model and the DBMS.
We first express the requested change in a \emph{request contract}
so that the checker has an explicit description to compare with the candidate.
This contract describes which data to change, how to change
it, and what must remain unchanged.
Figure~\ref{fig:motivation} highlights the request contract's selection
condition.

We assume that text-to-SQL models generate SQL
directly, as is common in existing systems.
We treat such a text-to-sql model as
\textit{untrusted} since we do not assume that its output implements the request. We use a separate model, named as contract extractor, to read the request and schema to produce the request contract.
We also parse the candidate SQL into a candidate contract in the
same representation and compare it with the request contract before
execution. The comparison uses symbolic checking to reason about possible rows.
For supported row-local writes, \sys{} can prove that the
candidate and request contract have the same side effects on every
admissible instance or find a row that exposes a difference.
For example, an inactive sales employee can reveal the omission in
Figure~\ref{fig:motivation} even if the given database instance has no such row.

We extend this symbolic comparison beyond row-local writes to
support insertions, ordered programs, and writes that depend on other rows
or tables. We compare the rows added by insertions and, for programs, combine
the changes in statement order, including later changes to inserted rows.
For dependencies across rows or tables, we represent a limited number of
rows per table symbolically and search for differences between the resulting
database instances. Comparisons that remain undecided pass to fallback checks using execution or an LLM judge.

We construct two datasets of labeled request-candidate pairs from text-to-SQL benchmarks: \bench{} for single writes and \prog{} for ordered
programs. With the same extracted contracts, adding symbolic checks reduces end-to-end misses by 56--100\%
across both datasets and extractors, with at most nine additional
false alarms.
We make three contributions.
\begin{enumerate}
\item To the best of our knowledge, we present the first study of faithfulness
checking specifically for text-to-SQL writes.
\item We develop \sys{} to check candidate writes and programs
against a request. For supported row-local writes and programs,
we compare row transitions and the multiset of remaining inserted rows to
establish equivalence.
\item We construct \bench{} and \prog{} to evaluate \sys{}.
We show that symbolic checks detect errors missed by execution
and that most approved candidates produce the change specified by the request contract.
\end{enumerate}

%% file: figures/fig_motivation_oneline.tex
\begin{figure}[t]
\centering
\includegraphics[width=\columnwidth]{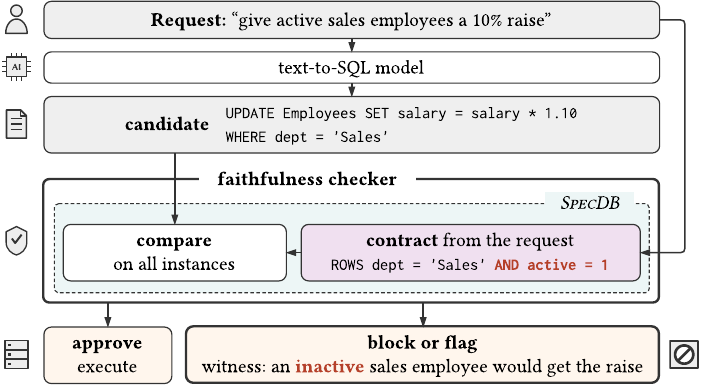}
\caption{Checking the active sales raise before execution.}
\Description{A user request flows to a text-to-SQL model, which produces a
candidate UPDATE that omits the active condition. A faithfulness checker sits
before the database. Inside it, SpecDB extracts a request contract from the request on
a separate path. The contract retains the highlighted active condition and
is compared with the candidate under modeled SQL semantics.
The checker either approves the candidate, which forwards it for execution on the database instance,
or blocks or flags it: an inactive sales employee would also get the raise.}
\label{fig:motivation}
\end{figure}

%% file: sections/2_problem.tex
\section{Problem Formulation}
\label{sec:problem-formulation}

Let $\Sigma$ denote the database schema and $D$ denote the current database instance, where
$D\models\Sigma$. For a natural-language request
$x$, a text-to-SQL model $M$ produces a candidate query $q=M(x)$. Specifically, we consider \emph{write queries}, including \texttt{INSERT}, \texttt{UPDATE}, and \texttt{DELETE}
statements. We refer to a single statement
as a \emph{write}, and an ordered sequence of write statements as a \emph{program}.
To assess whether $q$ implements the request, we represent the change after executing $q$ on the database instance, referred to as the query side effect.

\begin{definition}[Query side effect]
\label{def:side-effect-semantics}
For a write query $q$ and a given database instance $D\models\Sigma$, the
\emph{query side effect} $\operatorname{SE}_\Sigma(q,D)$ is the database
instance resulting from executing $q$ on $D$.
\end{definition}

Similarly, the query side effect for a program is the database instance obtained after executing all statements in the ordered sequence. We consider two query side effects to be \emph{equivalent} on $D$ when the resulting
instances are the same.

Note that the candidate query $q$ may not truly implement the request $x$. If reference SQL $q'$ that truly implements the request $x$ were available, we could compare
$\operatorname{SE}_\Sigma(q,D)$ with $\operatorname{SE}_\Sigma(q',D)$ to check whether $q$
produces the requested change on $D$.

However, the equivalence on instance $D$ may not generalize to other instances.
For example, $q$ may contain an additional filter that does not appear in $q'$.
Depending on the exact values in $D$, such a filter may not exclude any
rows, while a different instance $D'$ may reveal such a difference.
Moreover,
the database instance $D$ may evolve into $D'$ with different data over time while still satisfying
$\Sigma$.
We therefore require $q$ to implement the requested change on every possible
instance satisfying $\Sigma$.

In practice, $q'$ is not available for the request $x$. Let $\operatorname{SE}_\Sigma(x,D)$ denote
the resulting instance required by the request $x$ on the database instance $D$. We call a query faithful when its query side effect is equivalent to
this requirement on every such instance.

\begin{definition}[Faithfulness]
\label{def:write-faithfulness}
A write query $q$ is \emph{faithful} to a request $x$ under $\Sigma$ when
its query side effect is equivalent to the intended query side effect on
every instance satisfying $\Sigma$,
\[
  \forall D \models \Sigma:\quad
  \operatorname{SE}_\Sigma(q,D) = \operatorname{SE}_\Sigma(x,D).
\]
Otherwise $q$ is \emph{unfaithful}, and an instance satisfying $\Sigma$
on which the query side effects differ is a \emph{witness}.
\end{definition}

\input{figures/fig_symbolic}

Different SQL statements can therefore be faithful to the same request.
Programs may also pass through different intermediate states, provided
that their final query side effects are equivalent to the requested change on
every instance satisfying $\Sigma$.
Our objective is to check whether a candidate SQL query $q$ is faithful to the natural-language request $x$ and flag or block any unfaithful queries before execution
on the database instance.

%% file: figures/fig_symbolic.tex
\begin{figure*}[t]
\centering
\includegraphics[width=0.95\textwidth]{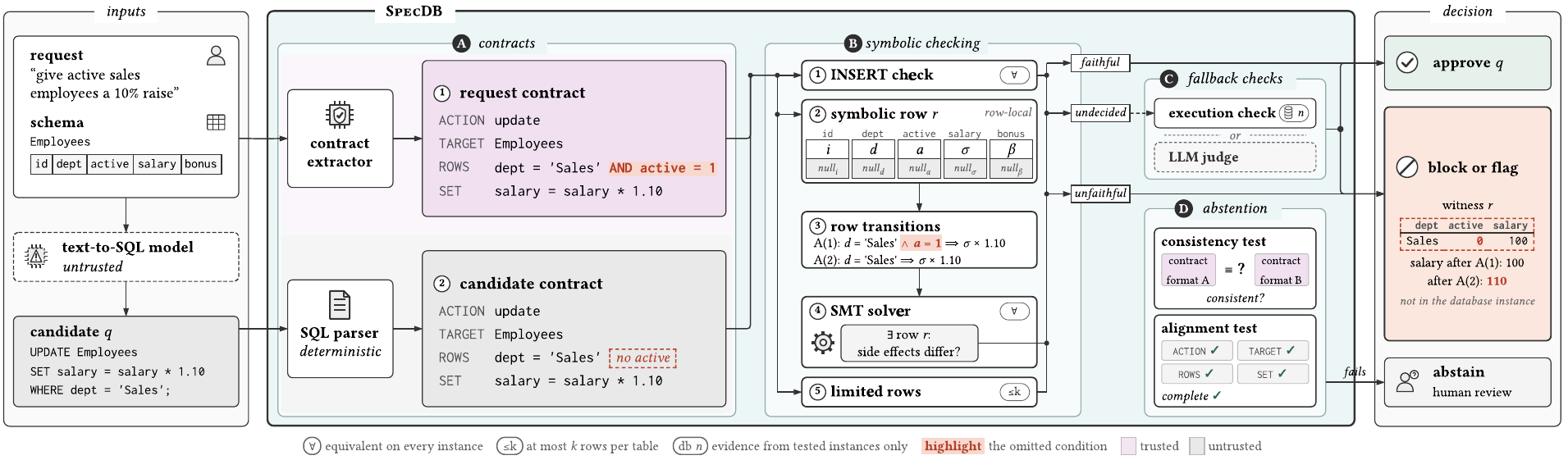}
\caption{Overview of our \sys{}, which consists of four main parts: (A) The contract extractor produces the request contract, and a SQL parser produces the candidate contract. (B) We convert the contracts into a symbolic representation and employ symbolic checking to assess equivalence. (C) For undecided cases, we further use fallback methods, including execution checks and an LLM judge. (D) To assess the quality of the extracted request contract, we use consistency and alignment tests and send flagged requests for human review. The system returns an approve, block, or abstain decision.}
\Description{A left-to-right SpecDB diagram for a request to give active Sales
employees a 10 percent salary raise. The candidate UPDATE omits the active
condition. Component A constructs a request contract with the contract extractor and
a candidate contract with a SQL parser. Component B contains an INSERT check,
a symbolic row representation, row transitions, an SMT solver, and checking
with limited rows. Component C applies an execution check or an LLM judge
when symbolic checking leaves the comparison undecided. Component D assesses
the request contract through consistency across formats and alignment with
the request. The outputs are approve, block or flag, and abstain for human
review. The illustrated witness is an inactive Sales employee whose salary
remains 100 under the request but becomes 110 under the candidate, although
no such row is present in the database instance.}
\label{fig:system-overview}
\end{figure*}

%% file: sections/3_system.tex
\section{The \sys{} System}
\label{sec:system}

\subsection{System Overview}
\label{sec:system-overview}

To check whether candidate SQL is faithful to a user's request, a
straightforward solution is to train a separate model to predict
faithfulness from the request and candidate. However, its prediction can be uncertain and
may not identify where the candidate departs from the request.
Another approach is majority voting over multiple SQL candidates generated
by an ensemble of trusted models, but this requires multiple model
inference calls and still offers no explanation for the decision.
We thus aim for a more systematic approach
that provides explicit evidence for the decision.

To address the limitation, we first make the requested changes explicit using
a separate model, the \emph{contract extractor}. Given the request
and schema, we use the extractor to specify which data to change and what values to write. We call such a specification a \emph{request contract}.
With the specification, we propose \sys{} to compare the candidate SQL
with the request contract, as shown in Figure~\ref{fig:system-overview}. The system consists of four main parts.
In part~(A), the extractor produces a request
contract for the given request, and a SQL parser represents the candidate's changes as a
candidate contract in the same form. We will describe these contracts in
Section~\ref{sec:contracts}.
Then, we compare the requested and candidate changes using symbolic checking~(B), which will be discussed in Section~\ref{sec:symbolic-checking}.
If the comparison remains undecided, we apply fallback checks~(C),
using execution checks or an LLM judge,
which we will detail in Section~\ref{sec:fallback-check}.
The extractor may misread the request. In part~(D),
we test the request contract and abstain for human review if a test
flags it (Section~\ref{sec:abstention}).

\subsection{Contracts}
\label{sec:contracts}

The core of the system is the idea of contracts. A contract
can be seen as a formalized way of describing all essential components
of a database change, including what to change, how to change
it, and what should remain unchanged.
By translating both the request and the candidate SQL into the
same representation, we can then compare the corresponding components and
examine whether the candidate implements the requested changes.

To construct this representation, we consider database write statements, which can be summarized using the following templates,
where brackets indicate an optional clause.
\begin{lstlisting}[language=SQL]
UPDATE table SET assignments [WHERE predicate]
DELETE FROM table [WHERE predicate]
INSERT INTO table (columns) VALUES rows
\end{lstlisting}
As can be observed, although these statements perform different operations, they share common components: a target table and a specification of how its rows should change. We collect these
common elements into a contract, denoted by
\[
  s=(\mathit{op},R,\phi,E).
\]
The \emph{operation} $\mathit{op}$ specifies whether the write inserts,
updates, or deletes data, and $R$ is the target table. Within this table,
the change depends on which rows are selected and what values are written.
We represent these through the \emph{selection predicate} $\phi$ and the
\emph{assignments} $E$. The contract uses table and column names declared
in the schema, together with the columns' declared types.
Note that \texttt{INSERT} statements do not use $\phi$ to select existing rows, while \texttt{DELETE} statements have no assignments.

For \texttt{UPDATE} and \texttt{DELETE} statements, we need to represent
the complete \texttt{WHERE} condition in the selection predicate to capture
all individual conditions in the request and how they are combined using
logical operations.
Since \texttt{WHERE} conditions can have different syntactic forms, we represent
the selection predicate $\phi$ in disjunctive normal form (DNF), where
conditions are joined by \texttt{AND} within groups and the groups are joined
by \texttt{OR}, providing a common structure for the subsequent symbolic
translation. Each condition compares one column with constants,
or with the result of a subquery that reads other rows. An empty \texttt{WHERE} clause indicates selecting all rules, and thus can be translated into a TRUE value directly.

We discuss the assignments $E$ separately for two types of statements,
\texttt{UPDATE} and \texttt{INSERT}. For \texttt{INSERT} statements, the values
are directly assigned via the \texttt{VALUES} clause, with each value
corresponding to one column. We mainly discuss \texttt{UPDATE} statements,
where $E$ maps each column assigned by \texttt{SET} to a value or expression,
specifically: (a) If a column is set to a value, the value can be of the given
type or NULL. (b) If a column is set using an expression, the expression can
refer to another column or combine a column value with constants through
supported arithmetic operations. In such cases, column references read
the values before the update, so $E$ retains the expression describing
how the new value depends on existing data.

The assignments also determine which columns remain unchanged. For an
\texttt{UPDATE}, each selected row retains its original values in columns
not assigned by $E$, while unselected rows remain unchanged in every
column. These preserved values are included when comparing the resulting
rows. Similarly, a \texttt{DELETE} preserves the values of surviving rows, and an
\texttt{INSERT} preserves the existing rows.
Together, these requirements describe the resulting database instance, including data outside the requested changes.

To compare the requested changes with the candidate, we obtain a
contract from each. For a candidate SQL query $q$ in the forms described
above, we parse its components into a \emph{candidate contract} $\hat{s}$.
The extractor independently extracts the requested change from the
request and schema as a \emph{request contract} $s$.

The extractor can write the contract fields in different formats,
which we translate into the common representation. For example, it can produce SQL directly or express the fields in other formats, such as JSON.
Figure~\ref{fig:system-overview}~A(1) and A(2) illustrate the
\emph{clause format}, which makes the contract's components explicit
through named clauses. The operation and target table appear as
\texttt{ACTION} and \texttt{TARGET}, while \texttt{ROWS} and \texttt{SET}
express the selection predicate and assignments. Note that the exact format used is orthogonal to our proposal, and we will study the impact of
the output format empirically in our experiments later.

{\small
\begin{example}
\label{ex:contracts}
The employee example illustrates how the contract describes the
requested.
The request contract $s$ in Figure~\ref{fig:system-overview}~A(1) represents
\texttt{UPDATE Employees SET salary = salary * 1.10 WHERE dept = 'Sales' AND active = 1}.
The raise updates the \texttt{Employees} table, so the clause format
uses \texttt{ACTION update} and \texttt{TARGET Employees}, giving
$\mathit{op}=\texttt{UPDATE}$ and $R=\texttt{Employees}$.
To restrict the raise to active sales employees, \texttt{ROWS} specifies
\texttt{dept = 'Sales' AND active = 1}, so $\phi$ has one DNF group
containing these two conditions. The raise uses the existing salary,
so \texttt{SET} specifies \texttt{salary = salary * 1.10}, and $E$ maps
\texttt{salary} to \texttt{salary*1.10}.
We parse the candidate SQL into the same representation as the candidate
contract $\hat{s}$ shown in A(2), whose \texttt{ROWS} clause omits
\texttt{active = 1}.
\end{example}}

\subsection{Contract Equivalence Checking}
\label{sec:symbolic-checking}

After obtaining the request contract $s$ and the candidate contract
$\hat{s}$, we next compare them symbolically to determine whether they specify
equivalent database changes. We first consider individual writes and then extend the comparison to SQL programs and writes that depend on other rows or tables. Comparisons that remain undecided after these symbolic checks pass to the fallback checks in Section~\ref{sec:fallback-check}.

\subsubsection{INSERT Check}
\label{sec:insert-check}

An \texttt{INSERT} adds new rows rather than changing existing rows.
When an \texttt{INSERT} gives literal values, the request and
candidate contracts explicitly describe the rows to add. We can
therefore compare these rows directly.
However, the listed values may not fully describe the stored rows. An omitted column may receive a schema default, and a given value may undergo a type conversion when stored. We therefore account for these defaults and conversions before comparing the resulting rows. When we cannot decide the comparison directly, the comparison remains undecided.

\subsubsection{Row-Local Writes}
\label{sec:symbolic-verification}

For \texttt{UPDATE} and \texttt{DELETE}, comparing their fields alone is insufficient,
since different selection predicates or assignment expressions may still
produce equivalent query side effects. We therefore represent possible
database values using variables and compare the changes symbolically.

As SQL can describe complex changes, for example through nested
subqueries, an \texttt{UPDATE} statement can compare a row with an aggregate
over the table or look up other rows through a subquery.
In such cases, whether a row changes can depend on other rows of the same
instance, making the requested and candidate changes difficult to compare directly.
We first consider writes whose changes depend only on each
row's existing values and statement constants.

Formally, we define \emph{row-local writes} as follows.

\begin{definition}[Row-local write]
\label{def:row-local-dml}
For a given table $R$ under schema $\Sigma$, a statement on $R$ is row-local when
each row's selection and post-write values or existence depend only on that
row and constants in the statement.
\end{definition}

A contract $p$ extracted from a row-local write statement can therefore
be treated as a function on one row. We call such contracts \textit{row-local contracts}. For a row $r$ and a column $c$ of the
target table $R$, let the selection predicate $\phi_p(r)$ hold when the
contract selects the row, and for an \texttt{UPDATE}, denote the cell value in column $c$ after the write when row $r$ is selected by $E_p(r)[c]$.
We denote the set of columns of $R$ by $\operatorname{cols}(R)$.
Writing the set of rows of the target table as $\mathit{Row}_R$ and denoting
deletion by $\bot$, we define the \emph{row transition}
$\tau_p:\mathit{Row}_R\rightarrow\mathit{Row}_R\cup\{\bot\}$, which gives the result $\tau_p(r)$ of applying the write to row $r$,
\[
  \tau_p(r)=
  \begin{cases}
    \{c\mapsto E_p(r)[c]\mid c\in\operatorname{cols}(R)\} & \text{if $p$ is an \texttt{UPDATE} and $\phi_p(r)$,}\\
    \bot & \text{if $p$ is a \texttt{DELETE} and $\phi_p(r)$,}\\
    r & \text{otherwise.}
  \end{cases}
\]
For the target table $R$, applying the row transition $\tau_p$ to each row produces the side effect on the table after the write.

Since row-local transitions act independently on each row, if two
transitions are functionally equivalent, then applying them to any given
instance of table $R$ produces the same side effect. Assuming that schema
constraints apply to individual rows and no triggers or other cross-row
effects are executed, then the following theorem holds.

\begin{theorem}[Single-row reduction]
\label{thm:single-row}
For two row-local contracts $s_1$ and
$s_2$ on the same table $R$, their side effects are equivalent on every
instance if and only if no row $r$ satisfying the schema constraints $\Sigma_R(r)$ has
$\tau_{s_1}(r)\ne\tau_{s_2}(r)$.
\end{theorem}

\begin{proofsketch}
This can be proved by contradiction.
Suppose $\tau_{s_1}(r)=\tau_{s_2}(r)$ for every row $r$ satisfying
$\Sigma_R(r)$, but the side effects differ on some instance.
Each row in that instance has the same resulting values or is deleted
by both contracts. Applying the transitions independently therefore
produces the same side effect on $R$.
Other tables remain unchanged under the model, contradicting the assumed
difference.
Conversely, suppose the side effects are equivalent on every instance, but the
transitions differ on a row $r$ satisfying $\Sigma_R(r)$.
Since the constraints apply to individual rows, consider an instance
whose target table contains only $r$. The contracts differ in the
resulting values or in whether the row survives, so their side effects
differ, contradicting the assumed equivalence.
\end{proofsketch}

\subsubsection{Searching for a Differing Row}
\label{sec:symbolic-comparison}
By Theorem~\ref{thm:single-row}, to assess whether two row-local contracts,
$s$ and $\hat{s}$, are equivalent, it is sufficient to ask whether there exists some row
satisfying the schema constraints that makes their row transitions $\tau_s(r)$
and $\tau_{\hat{s}}(r)$ differ: if such a row exists, it serves as a witness
that shows how the candidate SQL departs from the request contract;
otherwise, the two contracts will lead to equivalent results on every instance.

If both contracts delete the row, or neither selects it, the results for that row will be equivalent. To find differing rows, we first discuss the three ways in which two contracts can treat a row differently:
(a)~Exactly one of them deletes the row. (b)~Both contracts select and retain the
row, but they assign some column $c$ different values,
$E_s(r)[c]\ne E_{\hat{s}}(r)[c]$. (c)~Only one contract selects the row,
and its assignment changes a cell. Thus, to assess equivalence, we need to determine whether any row reveals one of the above differences.

We represent the row as a \emph{symbolic row} $r$ that conforms to the schema constraints $\Sigma_R(r)$ and describes every possible row without fixing values from a specific database instance. The symbolic row $r$ contains a variable $v_c$ of the given type for each column $c$. For simplicity, we assume for now that no cell is NULL and defer the discussion of NULL semantics to Section~\ref{sec:sql-semantics}.

We next encode these differences as a symbolic condition on the row transitions.
For either contract $p$,
let the survival condition $e_p(r)$ be a Boolean expression indicating whether row $r$ remains
after the write.
\[
  e_p(r)\equiv\bigl(\tau_p(r)\ne\bot\bigr).
\]
For simplicity, we use $P_p(r)$ to denote the expression that represents the column values after applying the write, and we can then represent the row transition as
\[
  \tau_p(r)=
  \begin{cases}
    P_p(r), & \text{if $e_p(r)$ holds},\\
    \bot, & \text{otherwise.}
  \end{cases}
\]
For case~(a) discussed previously, we use
$D_{\mathit{exists}}(r)$ to represent the condition where
$e_s(r)$ and $e_{\hat{s}}(r)$ differ:
\[
  D_{\mathit{exists}}(r)\equiv e_s(r)\ne e_{\hat{s}}(r).
\]
For cases~(b) and~(c), we use
$D_{\mathit{cells}}(r)$ to represent the condition where both
outputs retain the row but have different post-write values
in at least one column. We have
\[
  \begin{aligned}
    D_{\mathit{cells}}(r)
      &\equiv e_s(r)\land e_{\hat{s}}(r)\\
      &\quad{}\land\bigvee_{c\in\operatorname{cols}(R)}
        \bigl(P_s(r)[c]\ne P_{\hat{s}}(r)[c]\bigr).
  \end{aligned}
\]
Here, $P_p(r)[c]$ denotes the resulting value of column $c$ in table $R$.
Then we can write the difference condition
\[
  F_{\mathit{diff}}(r)=
  \Sigma_R(r)\land
  \bigl(D_{\mathit{exists}}(r)\lor D_{\mathit{cells}}(r)\bigr).
\]
Here, $\Sigma_R(r)$ limits the search to rows that satisfy the modeled
constraints, including column types, and the remaining part describes exactly when the two
transitions differ. As a result, any assignment of values that satisfies
$F_{\mathit{diff}}$ gives a row that separates the two contracts.

We have now modeled the problem as one Boolean expression. To find a differing row, we only need to determine whether any
assignment to the row variables makes $F_{\mathit{diff}}$ true.
Such a problem is known as a satisfiability problem, which can be solved with a satisfiability modulo theories (SMT)
solver~\cite{barrett2018satisfiability}.
We can therefore use any SMT solver, such as Z3~\cite{de2008z3}, that
supports all the operations used in our model, including arithmetic.

Solving $F_{\mathit{diff}}$ gives three possible outcomes:
(a)~If it is satisfiable, the returned values from the solver form a witness on which the candidate contract differs from the request contract, as illustrated
in Step~B(4) of Figure~\ref{fig:system-overview}.
(b)~If it is unsatisfiable, meaning no row can distinguish two contracts, thus they are equivalent.
(c)~If the solver times out or returns an inconclusive result, the
comparison remains undecided.

\subsubsection{Translating SQL Expressions and Predicates}
\label{sec:sql-semantics}

We now discuss how to translate SQL expressions to symbolic expressions while preserving SQL semantics. We first explain how to represent a cell's value and whether
it is NULL. We then use this representation to translate assignment
expressions and selection predicates, and finally compare the resulting
cells.

\noindent\textbf{NULL values.}
Since SQL allows a cell to contain NULL, we need to distinguish NULL from
an ordinary value when representing the row symbolically. We therefore
pair each value variable $v_c$ with a Boolean flag $n_c$ indicating
whether the cell is NULL.
\[
  r[c]=(v_c,n_c),\qquad
  n_c\in\{\mathit{true},\mathit{false}\}.
\]
When $n_c$ is true, the cell is NULL and $v_c$
is unused. Otherwise, the cell contains $v_c$. For a column declared
\texttt{NOT NULL}, we require $n_c$ to be false, i.e., $\neg n_c$.

\noindent\textbf{Expressions.}
Similarly, we translate each
assignment expression into its resulting value and NULL flag. For a column reference, we use the column's value and NULL flag before the write. For a supported arithmetic expression, we translate its
operands and combine them according to the SQL operation and operand
types. When the operation propagates NULL, the result's flag is true
whenever an operand is NULL.

\noindent\textbf{Three-valued predicates.}
To determine which rows a write selects, we need to translate the selection predicate
while preserving SQL's \emph{three-valued logic}. In SQL, a predicate can be true, false, or
unknown, and only true selects a row. For example, \texttt{active = 1}
is unknown when \texttt{active} is NULL. Although false and unknown both
leave the row unselected, negation treats them differently. Negating
false gives true, while negating unknown still gives unknown.

We therefore represent each predicate with two Boolean conditions: a \textit{true condition} and a \textit{false condition}.
When the predicate evaluates to unknown, neither condition holds.
For a compound predicate, we construct these conditions from those of its operands.
For \texttt{AND}, the true condition requires both operands to be true, while the false condition requires at least one operand to be false.
For \texttt{OR}, the true condition requires at least one operand to be true, while the false condition requires both to be false.
\texttt{NOT} exchanges the true and false conditions.
After translating the complete predicate, we use its true condition as
the selection condition $t_p(r)$.

\noindent\textbf{Cell equality.}
After representing each cell, we need to represent whether two cells are equivalent after the write. In this case, NULL values should be compared differently than in SQL: specifically, in SQL, comparing two NULL values evaluates to unknown, while in our case, if two resulting cells are NULL, they should be treated as equivalent. We therefore compare
the NULL flags first. If both flags are true, the cells are equivalent regardless
of their value variables. If only one flag is true, the cells
differ. Otherwise, both cells are non-NULL, so we compare their values directly.
For two corresponding cells represented by $(v_c,n_c)$ and $(v'_c,n'_c)$, we define
\[
 \operatorname{EqCell}((v_c,n_c),(v'_c,n'_c))=
 (n_c\land n'_c)\lor(\neg n_c\land\neg n'_c\land v_c=v'_c).
\]
In the difference condition, we thus use the above equation to check for cell equivalence after writes.

\subsubsection{Constructing Transitions}

We now combine the translated predicates and assignments
to construct a symbolic row transition. Recall that for a contract $p$,
$e_p(r)$ indicates whether row $r$ survives the write, and $P_p(r)$ produces its post-write cells when the row survives.
Since the construction depends
on the operation type, we consider \texttt{UPDATE} and
\texttt{DELETE} separately to construct $P_p(r)$.

\noindent\textbf{UPDATE.}
An \texttt{UPDATE} changes cell values while retaining the row, so
$e_p(r)=\mathit{true}$, i.e., the row always survives. For each column
$c$, we use $E_p(r)[c]$ to denote the cell value for $c$ after the write when the row is selected. Then $E_p(r)[c]$ can be represented as a value and NULL flag pair. Two cases arise: (a)~If the column is assigned, then $E_p(r)[c]$
is the translated assignment expression. (b)~If the column is unassigned,
we set $E_p(r)[c]=r[c]$, where $r[c]=(v_c,n_c)$ is the original cell, with original
value $v_c$ and NULL flag $n_c$. Using the selection condition, we write the resulting cell as
\[
  P_p(r)[c]=\operatorname{\texttt{ite}}(t_p(r),E_p(r)[c],r[c]),
\]
where $\operatorname{\texttt{ite}}$ denotes an if-then-else choice. It chooses
$E_p(r)[c]$ when $t_p(r)$ is true, i.e., when the row is selected, and
retains $r[c]$ otherwise.

\noindent\textbf{DELETE.}
\texttt{DELETE} statements remove selected rows instead of assigning new cell
values. The row survives when it is not selected, so $e_p(r)=\neg t_p(r)$, and every surviving row retains its original
cells, $P_p(r)[c]=r[c]$. Both
operations leave other tables unchanged.

For both \texttt{UPDATE} and \texttt{DELETE} statements, the selection predicate can be translated, with its true condition used as the selection condition $t_p(r)$ based on our discussion in Section~\ref{sec:sql-semantics}.
The construction returns the survival condition and post-write cells, $(e_p(r),P_p(r))$.
If any element in the contract cannot be translated properly, such as an unsupported user-defined function (UDF), the transition construction remains undecided.

\subsubsection{Row-Local Symbolic Checking}

We now bring these steps together to check whether the candidate and request contract produce equivalent database changes.
Algorithm~\ref{alg:verify-row} summarizes the row-local
checking procedure.

\begin{algorithm}[t]
\small
\caption{\texttt{checkRowLocalSymbolic}}
\label{alg:verify-row}
\begin{algorithmic}[1]
\Require request contract $s$, candidate SQL $q$, schema $\Sigma_R$
\Ensure faithful, unfaithful with witness, or \textsc{Undecided}
\State $\hat{s}\gets\operatorname{ParseCandidate}(q)$ \label{line:verify-parse}
\If{parsing fails or the target tables differ} \State \Return \textsc{Undecided} \label{line:verify-parse-failure} \label{line:verify-target} \EndIf
\If{$\operatorname{Canonical}(s)=\operatorname{Canonical}(\hat{s})$}
  \State \Return faithful \Comment{structural check} \label{line:verify-structural}
\EndIf
\State Create symbolic row $r$ subject to $\Sigma_R(r)$ \label{line:verify-row}
\State $(e_p,P_p)\gets\operatorname{transitionConstruction}(p,r)$ for $p\in\{s,\hat{s}\}$
\If{either construction is undecided} \State \Return \textsc{Undecided} \label{line:verify-construction} \EndIf
\State Form $F_{\mathit{diff}}(r)$ from the two transitions \label{line:verify-difference}
\State $z\gets\operatorname{SMT}(F_{\mathit{diff}}(r))$ \label{line:verify-solve}
\If{$z=\mathit{sat}$} \State \Return unfaithful and row $r$ from $z$ \label{line:verify-witness} \EndIf
\If{$z=\mathit{unsat}$} \State \Return faithful \label{line:verify-agreement} \EndIf
\State \Return \textsc{Undecided} \label{line:verify-undecided}
\end{algorithmic}
\end{algorithm}

We first parse the candidate SQL into a candidate contract
(line~\ref{line:verify-parse}). If parsing fails or the target tables differ, the comparison remains undecided (line~\ref{line:verify-parse-failure}). Some comparisons can then be resolved
without constructing transitions or calling the solver. We apply a
\emph{structural check} that normalizes supported equivalent forms, such
as reordered conjunctions, and returns faithful when the two canonical
contracts coincide (line~\ref{line:verify-structural}). Different
canonical forms can still describe the same change, so the comparison
continues when they differ.
If the structural check does not establish equivalence, we proceed to
symbolic comparison. We then create a
symbolic row satisfying the schema constraints and construct a
transition for each contract using that same row, as described above
(lines~\ref{line:verify-row}--\ref{line:verify-construction}).
After that, we form the difference condition $F_{\mathit{diff}}(r)$ using $\neg\operatorname{EqCell}$ for cell differences and pass it to the SMT solver
(lines~\ref{line:verify-difference}--\ref{line:verify-solve}). A
satisfiable condition yields a witness of non-equivalence
(line~\ref{line:verify-witness}), while an unsatisfiable one establishes
equivalence under the modeled SQL semantics
and, if the request contract is correct, faithfulness to the
request
(line~\ref{line:verify-agreement}). Parsing failures
(line~\ref{line:verify-parse-failure}), unsupported transition
construction (line~\ref{line:verify-construction}), and inconclusive
solver results (line~\ref{line:verify-undecided}) also leave the
comparison undecided.

\subsubsection{Extending to SQL Programs}
\label{sec:program-verification}

So far, each contract describes a single write. In
practice, however, a text-to-SQL model may translate a request into a
program that applies several writes in order. These writes can interact
because a later statement may read values written by an earlier one.
For example, consider a program that first activates employees and then
raises the salaries of active employees. An employee who was initially
inactive becomes active after the first statement and is therefore
selected by the salary update. If we reverse these statements, the
salary update runs before the employee becomes active, so the employee
does not receive the raise. Both orders leave the employee active, but
the employee's salary after the program may differ. We therefore need to model how the values change across statements.

Formally, we use an ordered sequence to represent a program contract
$S=\langle s_1,\ldots,s_n\rangle$ obtained through our contract extractor, and use $Q=\langle q_1,\ldots,q_m\rangle$ to denote a candidate program, which may use a different number or order of
statements.
To ensure $Q$ is faithful to $S$, their side effects must be equivalent on every database instance satisfying the schema.

We first consider programs consisting only of row-local \texttt{UPDATE} and \texttt{DELETE} statements on the same table $R$. We model how each statement changes a symbolic row step by step.

Each statement evaluates its selection predicate using the cell
values after the preceding statements. If the row still exists and is
selected, an \texttt{UPDATE} changes its assigned cells, while a
\texttt{DELETE} removes it. Otherwise, the row remains unchanged.

Formally, let $T_i(r)$ describe the result of applying the first $i$ statements to row $r$.
With $T_0(r)=r$ and $\tau_{s_i}(\bot)=\bot$, we have
\[
  T_i(r)=\tau_{s_i}(T_{i-1}(r)).
\]
The composed transition for the program $S$ is
\[
  T_S=\tau_{s_n}\circ\cdots\circ\tau_{s_1}.
\]

\texttt{INSERT} statements add new rows and leave existing rows unchanged. We thus construct the inserted rows from the given values, considering schema defaults and type conversions, and represent each cell with the same value and NULL flag pair. After a row is inserted, subsequent \texttt{UPDATE} and \texttt{DELETE} statements apply the same row transitions to its current values. Let $N_{s_i}$ be the rows added by statement $s_i$ and $A_i$ be the inserted rows that remain after the first $i$ statements. We have
\[
  A_i=\{\!\{\tau_{s_i}(a)\mid a\in A_{i-1},\ \tau_{s_i}(a)\ne\bot\}\!\}\uplus N_{s_i},
\]
Here $\{\{\}\}$ is a multiset that keeps duplicate rows, and $\uplus$ adds two multisets together while keeping copies. That is, at the $i$-th statement, we apply the current row transition to previously inserted rows, remove deleted rows, and add the rows inserted by the current statement. After translating all statements in the program, we obtain $A_S=A_n$ for the inserted rows. Thus, the complete program is then represented by $(T_S,A_S)$.

We construct the candidate's transition $T_Q$ and inserted rows $A_Q$ in the same way and compare $T_Q$ and $T_S$ using the difference condition for a single write, and compare $A_Q$ and $A_S$ directly.

\begin{theorem}[Single-row reduction for programs]
\label{thm:closure}
Let $S_1$ and $S_2$ be programs on the same table $R$. Each statement
is a row-local \texttt{UPDATE} or \texttt{DELETE}, or an \texttt{INSERT}
whose values are independent of the instance. If schema constraints apply
to individual rows, no triggers or other cross-row effects occur, and
both programs complete successfully on every instance satisfying the
schema, then their side effects are equivalent on every such instance
if and only if $A_{S_1}=A_{S_2}$ and $T_{S_1}(r)=T_{S_2}(r)$ for every
row $r$ satisfying $\Sigma_R(r)$.
\end{theorem}

\begin{proofsketch}
If both programs transform every row satisfying $\Sigma_R$ identically and have equal remaining inserted rows, their side effects are equivalent on every instance satisfying the schema.
Conversely, suppose both programs produce equivalent side effects on every instance. An empty target table gives $A_{S_1}=A_{S_2}$. For any row $r$ satisfying $\Sigma_R(r)$, a table containing only $r$ must also produce equivalent side effects. The inserted rows are the same in both outputs, so the result for $r$ must also be the same. Thus, both programs delete $r$ or return the same row, so $T_{S_1}(r)=T_{S_2}(r)$.
\end{proofsketch}

Additional constraints such as \texttt{CHECK} constraints can
cause a statement to fail. When the row-local check cannot account for these
constraints, we leave the comparison undecided and pass the pair to the
subsequent checks.
When programs write to more than one table, we can also compare them symbolically if writes to different tables are independent.
In this case, the side effect on each table
depends only on its own ordered subsequence of writes. We therefore
group statements by target table and compare these subsequences
separately.

\subsubsection{Symbolic Checking with Limited Rows}
\label{sec:finite-verification}
Statements that involve operations beyond row-local writes may select or change a row based on other rows or tables. In this case, the values of that row alone do not determine
the change. We
therefore need to consider several rows together.

For a single write, we proceed in three steps. \textbf{(1) Construct symbolic rows.} We extend the symbolic row representation to at most $k$ rows in each involved table, including tables read by either contract. Each possible row has its own variables for cell values and NULL flags, using the same cell representation as a single symbolic row discussed in Section~\ref{sec:sql-semantics}. A Boolean flag indicates whether each row is present, allowing the solver to represent tables with fewer than $k$ rows, including empty tables. We constrain cell values in the symbolic rows according to the schema, including column types, NULL restrictions, and uniqueness constraints.
\textbf{(2) Construct transitions.} We then construct a symbolic transition for each contract to determine which rows remain in its target table and their cell values after the write. The transition may read other represented tables, which remain unchanged.
\textbf{(3) Search for a witness.} We use the SMT solver to search for an instance on which the two side effects differ. The solver chooses which rows are present and assigns their cell values subject to the column types and modeled schema constraints. We first search small value pools based on contract constants and nearby numeric values, then broaden the search to other permitted values if needed. There are two cases: (a) SAT:~When the solver finds a satisfying assignment, the present rows and their assigned cell values form a witness instance, indicating that the candidate is unfaithful, so we block or flag it. (b) Otherwise, the comparison remains undecided and proceeds to fallback checks.

For programs, we follow a similar procedure and represent
all involved tables, with at most $k$ rows per table before execution. We then compose the statement transitions in program order. Dependencies across
tables may exist, so we cannot generally group statements by target table as
in Section~\ref{sec:program-verification}. Starting from the same symbolic tables,
we compare the programs' final side effects. Since the symbolic model does not
fully capture how SQL programs execute, we confirm each proposed witness by
executing both programs and block the candidate only when execution confirms
the difference. If no difference is confirmed, the comparison remains
undecided as in case~(b).

\subsection{Fallback Checks}
\label{sec:additional-checks}
\label{sec:fallback-check}
When the symbolic checks leave a comparison undecided, we apply a fallback check. We consider two common approaches: execution on the database instance and LLM judge.

\noindent\textbf{Execution check.}
\label{sec:execution-check}
For a single write, we render the request contract as SQL. Considering the size of the databases, we use small samples and execute the rendered SQL and candidate SQL on separate copies of each sample. We then compare the resulting side effects and repeat the comparison on additional instances constructed from the request contract and candidate.
If the side effects differ on any tested instance, then we have a witness and we block or flag the candidate. Otherwise, we permit approval based on the tested instances, which does not establish equivalence on every instance. Similarly, for programs, we execute each complete sequence in order and compare the resulting side effects.

\noindent\textbf{LLM as judge.}
Another option is to use the contract to represent the request and ask an LLM judge to assess faithfulness. Specifically, we provide the request, schema, candidate SQL, and request
contract rendered as SQL, then ask whether the candidate implements the
changes described by the contract. Similarly, for programs, we let the judge assess the complete ordered
sequences.

\subsection{Abstention}
\label{sec:abstention}

In practice, the extractor may misread the request
by omitting a condition or giving a value the user did not state.
To reduce errors caused by such misinterpretations, we assess the contract
against the request before using it to check candidates.
We explore two tests for assessing whether the contract
captures the requested changes. The tests can be used separately or together.
If either test flags the contract, we abstain and
send the request for human review.

\subsubsection{Consistency Test}

One simple strategy is to ask the extractor to produce a second request
contract. If the two contracts describe different changes, at least one
misinterprets the request. However, repeating the same prompt may
reproduce the same output and leave the misinterpretation unexposed.
We therefore ask the extractor for a second request contract in a
different contract format. The request and schema remain the same, while
the model must express the requested changes in another form.
We parse both outputs into the same contract representation and compare
them using the symbolic check described in Section~\ref{sec:symbolic-checking}.
If the check establishes that the two contracts are equivalent,
we then compare the request contract with the candidate contract.
Otherwise, we abstain.
Similarly, for programs, we compare the two program contracts in the same
way as a candidate program.

\subsubsection{Alignment Test}

Another strategy is to ask a language model to assess whether the contract extracted from the request actually aligns with the request. We consider this from two perspectives, examining whether the contract contains changes beyond the given request and whether the contract misses any required conditions or changes. Specifically,
we first split the contract into separate parts, including the operation and target,
selection conditions and how they are combined, assignments or inserted
values, and subqueries. Then we let the model assess each part separately to
identify changes that the user did not request or that differ from the request.
We then ask whether the complete contract
includes every requested condition and change.
The model assesses the contract as a whole to identify requested
conditions or changes that are missing. The model returns
one completeness judgment for the entire contract.
We combine the two questions in a single model call and abstain if the request contract fails the test.
Similarly, for programs, we split each statement of the program contract
into these parts. The completeness judgment also asks whether the program
performs each requested change once and orders its statements to give the
requested result.

%% file: sections/4_experiments.tex
\section{Experiments}
\label{sec:eval}

\subsection{Setup}
\label{sec:eval-setup}

\noindent\textbf{Source databases.}
Since existing benchmarks do not directly evaluate the faithfulness of write
queries, we construct \bench{} and \prog{} using the databases from
Spider~\cite{yu2018spider} and BIRD~\cite{li2023can}.

\noindent\textbf{\bench{} dataset.}
\bench{} contains requests for individual \texttt{UPDATE}, \texttt{DELETE},
and \texttt{INSERT} statements.
We construct \bench{} in two steps.
(1) \textbf{Reference generation.}
We construct a reference contract from the given database instance and its
schema, then render it as reference SQL.
We then use an LLM\footnote{Specifically, we use \texttt{gpt-6.1-sol}.} to express the intended change
as a natural-language request. To avoid ambiguity, we instruct the model to state
every value used by the reference and identify its column. To check that
the request reflects the change, we use two
text-to-SQL models\footnote{In our experiments, we use \texttt{Qwen3-14B} and
\texttt{Qwen2.5-32B-Instruct}.} to generate SQL from the request and schema, without showing them the reference SQL.
We then review and remove requests for which neither model implements the
reference change.
(2) \textbf{Candidate SQL and label generation.}
For each request, we include the reference SQL as a faithful
candidate and generate rule-based and model-written candidates.
(a) For the rule-based candidates, we
apply rewrites to the reference SQL that preserve its semantics, such as reordering conditions or assignments,
to produce faithful candidates by construction. We also introduce
controlled mutations, such as omitting conditions or changing the operation,
to produce candidates intended to be unfaithful. For candidates generated by
such rules, we assign intended labels along with the candidate SQL.
(b) To create model-written candidates, we use two text-to-SQL models
of different families\footnote{\texttt{Qwen2.5-Coder-7B-Instruct} and
\texttt{Llama-3.1-8B-Instruct}.} to generate SQL from the request and schema to reflect the error cases produced by text-to-SQL models.
To label these candidates, we compare their final side effects
with those of the reference SQL. We execute both on separate copies of the
original database and of constructed instances. We also test any witnesses
that the symbolic checks propose. We label a candidate as unfaithful only
when execution confirms a difference on at least one instance.
We use the same procedure to cross-check the intended labels of rule-based
candidates. Each request and one of its candidates form a
\emph{request-candidate pair}, with a faithful or unfaithful label.
A human reviewer double-checked the labels of all model-written candidates.

\noindent\textbf{\prog{} dataset.}
To construct \prog{}, we follow the same approach as \bench{} and generate
ordered sequences of 2--4 write statements over the same databases.
The sequences include writes that
depend on earlier changes and independent writes whose order can vary.
To determine whether a program depends on statement order, we execute
its statements in different orders and make the intended order explicit in the request when needed.
We apply the same
request review as for \bench{}. Each reference program must execute
on the complete database with foreign keys enforced. Candidates include
the reference program and variants generated by rules that reorder, omit,
duplicate, modify, merge, or split statements. We also collect programs
from the same two models used to generate candidates for \bench{}.
We apply the same labeling procedure as for \bench{}.

The detailed construction and aduit procedure can be found in our technical report~\cite{specdb_technical_report}.
Table~\ref{tab:datasets} counts distinct requests and labeled pairs per dataset.
Our code is available in~\cite{specdb_repository}.

\input{tables/draft_datasets}

\noindent\textbf{Metrics.}
Faithfulness checking can be treated as a classification task, with
unfaithful as the positive class. We therefore focus on false negatives
(FN) and false positives (FP). We call an FN a \textbf{miss}, where an
unfaithful candidate is approved, and call an FP a \textbf{false alarm},
where a faithful candidate is blocked or flagged. We report
misses / false alarms in our experiments unless stated otherwise.

\noindent\textbf{Baselines.}
We compare \sys{} with two groups of baselines. The first group
uses the request contract
extracted by \sys{}:
(1) \textbf{Exact match} compares normalized candidate and contract SQL directly, and only produce faithful if two strictly matches.
(2) \textbf{Execution match} compares their side effects after execution on
separate copies of the sampled database instance.
(3) \textbf{LLM judge w. contract} uses reference-guided
judging~\cite{zheng2023judging}. In a separate call, the model that extracted
the contract assesses the candidate given the request, database schema, and
contract SQL.
(4) \textbf{Constructed instances} uses \sys{}'s execution check to
compare the candidate and request contract on the sampled database instance and
on instances constructed from the candidate and request contract.
(5) \textbf{Post-state VeriEQL.}
VeriEQL~\cite{he2024verieql} checks equivalence between read queries.
We translate the request contract and candidate SQL into \texttt{SELECT}
queries that return the contents of each written table after the write.
We then use VeriEQL to compare these queries over input instances with
at most three rows per table.
The second group derives its own interpretation from the request and schema:
(6) \textbf{LLM judge} directly assesses faithfulness given the
request, database schema, and candidate, as in SQL critique~\cite{alrashed2026verify}.
(7) \textbf{Majority agreement} uses execution-based voting~\cite{sun2023sqlprompt}
to check a given candidate. It samples several SQL readings of the request and
approves the candidate when a majority of executable readings agree with it
on the tested instances.
(8) \textbf{Round-trip critique}~\cite{alrashed2026verify} asks an LLM to describe the candidate SQL
using the schema, then asks whether the description matches the request.

\noindent\textbf{Configuration.}
Following Spider and BIRD, we use SQLite as the underlying
DBMS and follow SQLite semantics in our symbolic checker implementation
and execution-based checks.
We use two main models, \texttt{Qwen3.5-9B} and \texttt{gpt-6-luna}, for contract extraction and judging. In each setting, we use the same model whenever a method
requires contract extraction or LLM judging.
By default, we use SQL as the contract format and execution fallback as the fallback method.
For symbolic checking, we use Z3~\cite{de2008z3}, limiting each solver query to 10 million solver
steps and one second. If either limit is reached, the comparison remains
undecided and passes to the next check.
For programs, we perform symbolic checking with limited rows on
at most six involved tables, with up to three rows per table.
Execution match and \sys{}'s execution check use the same sample of the
database instance. We select rows that satisfy a statement or subquery predicate.
We also include rows selected by either the candidate or the contract, but not both. We limit each selection to 200 rows, then
combine these selections and add referenced rows to preserve
foreign-key relationships.

\noindent\textbf{Research Questions.}
We organize the experiments around three research questions.
\textbf{RQ1.} How does our \sys{} compare with baseline methods in the end-to-end setting on single writes and programs?
(Sections~\ref{sec:eval-e2e}--\ref{sec:eval-style})?
\textbf{RQ2.} How do different contract formats and extractors affect the
end-to-end results (Section~\ref{sec:eval-format})?
\textbf{RQ3.} How does abstention change coverage and errors
(Section~\ref{sec:eval-abstention})?

\subsection{Experimental Results}
\label{sec:eval-main}

\subsubsection{End-to-End Comparison}
\label{sec:eval-e2e}

We first compare \sys{} with the baseline methods on \bench{} and \prog{}
in the \emph{end-to-end setting}, where we obtain the request contract using the contract extractor.
Due to model limitations, the contract extractor may not always produce the correct contract,
thus impacting the overall performance. In this setting, we do not apply abstention
and compare the overall performance of different methods on each dataset with both models in
Table~\ref{tab:e2e-main}.

\input{tables/draft_e2e_main}

\noindent\textbf{Single writes.}
We first compare the methods on \bench{} in Table~\ref{tab:e2e-main}.
With either model, \sys{} and exact match have the same number of misses.
Exact match raises more false alarms because equivalent SQL statements can
differ in form. Execution match raises the fewest false alarms. With
\texttt{Qwen3.5-9B}, execution match misses 91 unfaithful writes, and testing
constructed instances reduces this count to 25. Our symbolic checks
can find differences beyond the tested instances. \sys{} misses 11
unfaithful writes. In all 11 cases, the extracted contract differs from
the reference on tested instances. Compared with execution match, \sys{}
raises 86 more false alarms. At these counts, \sys{} has lower weighted
error when a miss costs more than about 1.1 false alarms. Post-state
VeriEQL misses 299 unfaithful writes and raises 131 false alarms on the
84.9\% of pairs it decides (shown in parentheses). It leaves a pair
undecided when the translation or query comparison fails. Its integer
encoding~\cite{he2024verieql} causes some misses by making predicates
with decimal literals unsatisfiable.
With \texttt{gpt-6-luna}, we extract contracts that match
the reference on tested instances for more requests. \sys{} misses no
unfaithful writes and raises 13 false alarms, giving it the fewest total
errors. It also avoids the 14 misses of execution with constructed instances
at the same false-alarm count. On the pairs it decides, post-state VeriEQL
misses 290 unfaithful writes and raises 14 false alarms.

\noindent\textbf{Programs.} We next compare the methods on
\prog{} in Table~\ref{tab:e2e-main}. With either model, \sys{} produces the
fewest misses plus false alarms. With \texttt{Qwen3.5-9B}, execution match
and execution with constructed instances miss 162 and 31 programs,
respectively, and \sys{} misses 4. Post-state VeriEQL misses 78 on the
pairs it decides. With \texttt{gpt-6-luna}, execution match misses
160 programs, execution with constructed instances misses 29, and \sys{}
misses 2. Post-state VeriEQL misses 75 on the
pairs it decides. \sys{} and execution with constructed instances raise
the same number of false alarms with each model. For programs, we compose
statement transitions in program
order to account for interactions between writes. Exact match misses one
more program than \sys{} with \texttt{Qwen3.5-9B} and one fewer with
\texttt{gpt-6-luna}. It raises many more false alarms because equivalent
programs can use different statement sequences. Among the baselines that
interpret the request directly, majority agreement has the fewest total
errors with either model.

\input{tables/draft_cost_summary}

\noindent\textbf{Cost.}
We next compare the end-to-end cost for different methods in Table~\ref{tab:cost}.
For \texttt{Qwen3.5-9B}, we deploy the model locally and report the elapsed time,
while for \texttt{gpt-6-luna}, we access it through an API and report the monetary cost.

With \texttt{Qwen3.5-9B}, contract extraction in our setup takes
1.39~s per pair for \bench{} and 2.22~s for \prog{} and is the main cost
for methods with request contracts. Among these methods, post-state VeriEQL
takes the longest time, adding about one second per pair to translate the
writes and compare the resulting queries. The LLM judge w. contract needs
another LLM call, but this call is still shorter than contract extraction,
as the output is a simple answer. For our \sys{}, the additional cost
beyond contract extraction is relatively low, around 0.14~s for \bench{}
and 0.31~s for \prog{}. The symbolic checks account for most of this time,
while the execution check adds little time when averaged over all pairs.
In our setup, we run the execution check on sampled data in memory.
Disk access or more rows may increase its running time.
Among methods without request contracts, the LLM judge directly produces
a decision, while majority agreement generates several SQL readings and
compares them with the candidate by execution. Round-trip critique spends
most of its time generating a description of the candidate before judging
it.

Costwise, with \texttt{gpt-6-luna}, the LLM judge w. contract
is the most expensive method with request contracts, as it needs another
LLM call. Round-trip critique is the most expensive method without request
contracts, as it generates a description before judging the candidate.
Our \sys{} shares the same model cost as exact match, execution match,
constructed instances, and post-state VeriEQL, as their only model cost
is contract extraction.

\input{tables/draft_ablation}

\subsubsection{Error Analysis}
\label{sec:eval-why}

We next examine how the different components contribute to \sys{}'s results and where the remaining errors come from. Besides the end-to-end setting, we
introduce the \emph{reference-contract setting}, in which
\sys{} receives the reference contract, i.e., the ground-truth contract. This isolates errors
in our checking mechanism from errors in the extractor's interpretation
of the request.
With the reference contract and both symbolic checks enabled,
\sys{} detects every candidate labeled unfaithful on both benchmarks.

\noindent\textbf{Contribution of the checks.}
In Table~\ref{tab:ablation}, we hold the contracts and
constructed instances fixed as we add the symbolic checks. With both
checks, end-to-end misses fall by 56--100\%, with at most nine additional
false alarms. We apply the row-local checks first because they can
establish equivalence for all possible instances. When they leave a
comparison undecided, we search for a witness with limited rows.
The row-local checks decide most pairs (77.1--81.8\%). With the
reference contract, they establish equivalence for 58.3\% of pairs on \bench{}
and 39.0\% on \prog{}. End to end, these shares are 56.8--58.0\% and
38.1--38.7\%, respectively. In both settings, the symbolic checks
establish equivalence to the given contract for about 95\% of the
candidates we approve on \bench{} and 90\% on \prog{}.

With the reference contract, execution misses 14 unfaithful
writes on \bench{}. Adding the row-local checks only reduces this count to 12,
and adding the limited-row check only reduces it to 1. With both checks,
\sys{} catches the remaining write.
For the one missed by limited-row check, the row-local checks detect that the
candidate can overwrite a timestamp that the request contract leaves unchanged.

We observe a similar pattern on \prog{}. With the reference
contract, execution misses 27 unfaithful programs. Adding the row-local
checks reduces this count to 12, and adding the limited-row check reduces
it to 0. With either extractor, the limited-row check gives the larger reduction
in misses. Together, the checks decide 87.1--91.6\% of pairs before
execution fallback.

\noindent\textbf{Sources of errors.}
\label{sec:eval-errors}
Table~\ref{tab:contract-candidate} groups pairs by whether the
extracted contract matches the reference on tested instances. With
\texttt{Qwen3.5-9B}, the extracted contract differs from the reference in all
11 \bench{} misses. When the candidate follows the same mistaken
interpretation, \sys{} can approve it. \sys{} also blocks candidates when
the extractor produces no usable contract, accounting for 77 of the 155
false alarms on \bench{}. With \texttt{gpt-6-luna}, the false alarms drop to
13, including seven cases with no usable contract.
On \prog{}, the extracted contract differs from the reference
in all four misses with \texttt{Qwen3.5-9B} and both misses with
\texttt{gpt-6-luna}.

\input{tables/draft_contract_candidate}

For execution match, misses can also arise when the database
instance does not expose a difference between the candidate and the reference.
To examine these cases, we select unfaithful pairs for which the candidate and reference produce
the same side effect on the complete database instance. Table~\ref{tab:hidden} gives the size of this subset and the misses under each extractor. In both datasets, checking the contract detects differences that execution misses
even when it uses every row of the given database instance.
On \prog{}, \sys{} catches all 154 pairs with either extractor.
Post-state VeriEQL decides 28--29 of the 35 \bench{} pairs and misses 11--14 of them, and misses 6 of the 151 \prog{} pairs it decides.

\input{tables/draft_hidden}

In the end-to-end setting, expanding execution match from the
sampled rows to the complete database reduces its misses by four or five
pairs for each dataset and model.

\noindent\textbf{Fallback choice.} In the end-to-end setting,
we replace the execution check with the LLM judge w. contract on pairs
the symbolic checks leave undecided, show in Table~\ref{tab:fallback}.
With both models on both datasets, the judge has the same
miss counts as the execution check and raises more false alarms. The
false alarms rise from 155 to 181 on \bench{} with \texttt{Qwen3.5-9B}
and from 19 to 109 on \prog{} with \texttt{gpt-6-luna}. The judge also
requires an additional model call for each undecided pair.

\input{tables/draft_fallback}

\subsubsection{Request Styles}
\label{sec:eval-style}

To further study the impact of the request styles on overall performance, we prompt an LLM to express each \bench{} reference SQL as requests in three styles
using \texttt{gpt-6.1-sol}. To ensure the information required by contract extraction is retained in the request, we require every style to preserve the requested
change, including all values and conditions, and keep the candidates and labels fixed.

The three styles differ in narrative context and how explicitly columns are
named. (1) The original \emph{explicit style} names the target table, written
columns, and conditions using the schema's names, stating the association
between each value and its column directly. (2) The \emph{scenario style}
places the same change in a user's situation, such as a cleanup task, while
keeping the requested columns and values explicit. (3) The \emph{implicit style}
leaves a column unnamed when its value identifies it, or describes the column
by its meaning, requiring the extractor to infer some column associations.
Table~\ref{tab:request-style} reports the end-to-end results with
\texttt{Qwen3.5-9B}.

We compare the 7,732 pairs from the 1,465 requests available in
all three styles.
Across all three styles, \sys{} produces the fewest misses, tied with exact
match. Explicit and scenario requests give similar results, while implicit
requests raise more false alarms. In the end-to-end setting, \sys{}'s false
alarms increase from 54 with explicit requests to 128 with implicit requests,
and its misses increase from none to 3. The other methods using the request
contract also raise more false alarms on implicit requests.
Fewer extracted contracts match the reference on tested
instances for implicit requests. Leaving columns implicit therefore
makes extraction less reliable.

\input{tables/draft_request_style}

\subsubsection{Contract Format}
\label{sec:eval-format}

We next study how contract format and fine-tuning affect extraction and the
end-to-end results. We compare three different formats: SQL, JSON and clause format as discussed in Section~\ref{sec:contracts}. We run \texttt{Qwen3.5-9B} locally and study the performance with only a prompt and with fine-tuning.
We fine-tune one LLM extractor per format using LoRA on 3,371 requests that the same
construction pipeline builds on 77 databases. These databases have different
schemas from those used in \bench{}. The reference contracts serve as training
targets. Table~\ref{tab:format} reports the end-to-end results. The contract
match column gives the percentage of requests for which the extracted contract and the reference SQL produce the same side effect
on the tested instances.

With the vanilla model, SQL contracts produce the fewest misses plus false
alarms and have the highest contract match percentage. JSON contracts produce
fewer misses but many more false alarms. They match the reference on the tested
instances less often, and some cannot be parsed. When extraction produces no
usable contract, we block the candidates before comparison, raising false
alarms for faithful candidates.
Fine-tuning increases the percentage of contracts that match the reference
on the tested instances and reduces false alarms in every format, with the
largest reduction for JSON. For SQL, false alarms fall from 155 to 39.
SQL yields the fewest misses plus false alarms with both the vanilla and
fine-tuned models. One possible explanation is that SQL is widely used in training LLMs, and thus it is more accurate. As performance with each format depends highly on the model's capability, using a more powerful model may improve results on all formats.

\input{tables/draft_formats}

\subsubsection{\sys{} with Abstention}
\label{sec:eval-abstention}

We evaluate abstention in the end-to-end setting to assess whether it
reduces errors caused by extraction. We use \texttt{Qwen3.5-9B} and \texttt{gpt-6-luna} as the contract extractors on both datasets, and use the clause format in addition to the default SQL format for the consistency test. We report the results with the consistency test,
alignment test, or both, shown in Table~\ref{tab:abstention}. We report the results on pairs that are not abstained, and also report the coverage in the parentheses, which is the fraction of all evaluated pairs that are not abstained.
Either the consistency test or the alignment test adds one
model call per request, and combining them requires up to two, reported in the calls column.

\input{tables/draft_abstention}

Both tests reduce errors caused by extraction. With \texttt{Qwen3.5-9B}, the consistency
test reduces false alarms on both datasets, while the alignment
test reduces misses on \bench{} from 11 to 1 at coverage similar to the
consistency test. On \prog{}, the alignment test also reduces false
alarms. We combine the tests by abstaining when either flags the request.
Together, the tests give the fewest misses plus false alarms on both
datasets, retaining 81.9\% of the \bench{} pairs and 85.6\% of the
\prog{} pairs. On \bench{}, the share of approved candidates
that are unfaithful falls from 0.19\% to 0.02\%.
With \texttt{gpt-6-luna}, the consistency test
alone retains 94.9\% of \bench{} pairs with no misses or false alarms.
On \prog{}, combining the tests reduces misses from 2 to 1 and false
alarms from 19 to 3 at 89.0\% coverage.
With both tests, we retain 82.1\% of \bench{} requests and
85.6\% of \prog{} requests with \texttt{Qwen3.5-9B}, and 87.9\% and
88.9\%, respectively, with \texttt{gpt-6-luna}.
These results indicate that, to
further improve performance, we can abstain on questionable cases and refer them for human review.

%% file: tables/draft_datasets.tex
\begin{table}[t]
\centering
\footnotesize
\setlength{\tabcolsep}{3pt}
\setlength{\aboverulesep}{0.2ex}
\setlength{\belowrulesep}{0.3ex}
\caption{Statistics of \bench{} and \prog{}, with unfaithful\,/\,faithful pairs by candidate source.}
\label{tab:datasets}
\begin{tabular}{lrr}
\toprule
& \bench{} & \prog{} \\
\midrule
requests & 1,892 & 451 \\
pairs & 9,850 & 5,164 \\
\midrule
reference & 0\,/\,1,892 & 0\,/\,451 \\
rule-based & 3,417\,/\,566 & 2,763\,/\,1,006 \\
model-written & 384\,/\,3,591 & 154\,/\,790 \\
all candidates & 3,801\,/\,6,049 & 2,917\,/\,2,247 \\
\bottomrule
\end{tabular}
\end{table}

%% file: tables/draft_e2e_main.tex
\begin{table}[t]
\centering
\footnotesize
\setlength{\tabcolsep}{3pt}
\setlength{\aboverulesep}{0.2ex}
\setlength{\belowrulesep}{0.3ex}
\caption{End-to-end results on \bench{} and \prog{}. Bold and underlined values mark the two lowest total error counts. Parentheses give the share of pairs post-state VeriEQL decides.}
\label{tab:e2e-main}
\begin{tabular}{lrrrr}
\toprule
 & \multicolumn{2}{c}{\bench{}} & \multicolumn{2}{c}{\prog{}} \\
\cmidrule(lr){2-3}\cmidrule(lr){4-5}
method & Qwen3.5-9B & gpt-6-luna & Qwen3.5-9B & gpt-6-luna \\
\midrule
exact match & 11\,/\,411 & 0\,/\,277 & 5\,/\,1,053 & 1\,/\,1,034 \\
execution match & \textbf{91\,/\,69} & 45\,/\,3 & 162\,/\,58 & 160\,/\,14 \\
LLM judge w. contract & 107\,/\,421 & 15\,/\,32 & 110\,/\,921 & 10\,/\,160 \\
LLM judge & 86\,/\,1,542 & 26\,/\,277 & 30\,/\,1,545 & 17\,/\,113 \\
constructed instances & 25\,/\,146 & \underline{14\,/\,13} & \underline{31\,/\,58} & \underline{29\,/\,19} \\
majority agreement & 35\,/\,187 & 15\,/\,40 & 35\,/\,97 & \underline{32\,/\,16} \\
round-trip critique & 266\,/\,730 & 67\,/\,246 & 115\,/\,993 & 47\,/\,127 \\
post-state VeriEQL & 299\,/\,131 (84.9\%) & 290\,/\,14 (83.8\%) & 78\,/\,39 (87.3\%) & 75\,/\,16 (87.4\%) \\
\sys{} & \underline{11\,/\,155} & \textbf{0\,/\,13} & \textbf{4\,/\,58} & \textbf{2\,/\,19} \\
\bottomrule
\end{tabular}
\end{table}

%% file: tables/draft_cost_summary.tex
\begin{table}[t]
\centering
\footnotesize
\setlength{\tabcolsep}{2pt}
\setlength{\aboverulesep}{0.2ex}
\setlength{\belowrulesep}{0.3ex}
\caption{End-to-end cost. We report mean time in seconds per pair, and model cost in US dollars per 1,000 pairs. For methods using request contracts, $+$ denotes additional cost beyond one extraction per pair. Blank cells indicate no additional cost.}
\label{tab:cost}
\begin{tabular}{lrrrr}
\toprule
 & \multicolumn{2}{c}{\texttt{Qwen3.5-9B} time (s)} & \multicolumn{2}{c}{\texttt{gpt-6-luna} cost (\$/1k pairs)} \\
\cmidrule(lr){2-3}\cmidrule(lr){4-5}
method & \bench{} & \prog{} & \bench{} & \prog{} \\
\midrule
\multicolumn{5}{l}{\textbf{With request contracts}} \\
\textbf{contract extraction} & 1.39 & 2.22 & 0.22 & 0.15 \\
\hspace{0.8em}exact match & +0.02 & +0.03 &  &  \\
\hspace{0.8em}execution match & +0.02 & +0.14 &  &  \\
\hspace{0.8em}LLM judge w. contract & +0.25 & +0.26 & +0.11 & +0.16 \\
\hspace{0.8em}\sys{} & +0.14 & +0.32 &  &  \\
\hspace{1.6em}- symbolic checks & +0.13 & +0.29 &  &  \\
\hspace{1.6em}- execution check & +$<$0.01 & +0.02 &  &  \\
\hspace{0.8em}constructed instances & +0.43 & +0.49 &  &  \\
\hspace{0.8em}post-state VeriEQL & +1.06 & +1.18 &  &  \\
\midrule
\multicolumn{5}{l}{\textbf{Without request contracts}} \\
\hspace{0.8em}LLM judge & 0.25 & 0.26 & 0.11 & 0.16 \\
\hspace{0.8em}majority agreement & 22.69 & 25.75 & 0.24 & 0.33 \\
\hspace{0.8em}round-trip critique & 24.50 & 38.79 & 0.28 & 0.40 \\
\bottomrule
\end{tabular}
\end{table}

%% file: tables/draft_ablation.tex
\begin{table}[t]
\centering
\footnotesize
\setlength{\tabcolsep}{2pt}
\setlength{\aboverulesep}{0.2ex}
\setlength{\belowrulesep}{0.3ex}
\caption{Reference-contract and end-to-end results. Each $+$ row adds the listed checks to execution. Parentheses give the share of all pairs decided by the symbolic checks before execution fallback.}
\label{tab:ablation}
\begin{tabular}{@{}llrrr@{}}
\toprule
Dataset & checks & reference & \texttt{Qwen3.5-9B} & \texttt{gpt-6-luna} \\
\midrule
\multirow{4}{*}{\bench{}} & execution & 14\,/\,0 & 25\,/\,146 & 14\,/\,13 \\
 & + row-local & 12\,/\,0 (81.8\%) & 23\,/\,151 (80.4\%) & 12\,/\,13 (81.5\%) \\
 & + limited rows & 1\,/\,0 (30.5\%) & 12\,/\,155 (30.3\%) & 1\,/\,13 (30.5\%) \\
 & + both (\sys{}) & 0\,/\,0 (88.6\%) & 11\,/\,155 (87.1\%) & 0\,/\,13 (88.4\%) \\
\midrule
\multirow{4}{*}{\prog{}} & execution & 27\,/\,0 & 31\,/\,58 & 29\,/\,19 \\
 & + row-local & 12\,/\,0 (78.4\%) & 17\,/\,58 (77.1\%) & 14\,/\,19 (78.3\%) \\
 & + limited rows & 0\,/\,0 (47.2\%) & 4\,/\,58 (47.4\%) & 2\,/\,19 (47.3\%) \\
 & + both (\sys{}) & 0\,/\,0 (91.6\%) & 4\,/\,58 (90.9\%) & 2\,/\,19 (91.5\%) \\
\bottomrule
\end{tabular}
\end{table}

%% file: tables/draft_contract_candidate.tex
\begin{table}[t]
\centering
\footnotesize
\setlength{\tabcolsep}{3pt}
\setlength{\aboverulesep}{0.2ex}
\setlength{\belowrulesep}{0.3ex}
\caption{End-to-end results for \sys{} grouped by whether the extracted contract matches the reference on tested instances.}
\label{tab:contract-candidate}
\begin{tabular}{@{}lrrrr@{}}
\toprule
 & \multicolumn{2}{c}{\texttt{Qwen3.5-9B}} & \multicolumn{2}{c}{\texttt{gpt-6-luna}} \\
\cmidrule(lr){2-3}\cmidrule(lr){4-5}
extracted contract & \bench{} & \prog{} & \bench{} & \prog{} \\
\midrule
matches reference & 0\,/\,9 & 0\,/\,0 & 0\,/\,0 & 0\,/\,5 \\
differs or unavailable & 11\,/\,146 & 4\,/\,58 & 0\,/\,13 & 2\,/\,14 \\
\bottomrule
\end{tabular}
\end{table}

%% file: tables/draft_hidden.tex
\begin{table}[t]
\centering
\footnotesize
\setlength{\tabcolsep}{3pt}
\setlength{\aboverulesep}{0.2ex}
\setlength{\belowrulesep}{0.3ex}
\caption{End-to-end misses on unfaithful pairs where the candidate and reference produce the same side effect on the complete database instance (35 \bench{} and 154 \prog{} pairs). Parentheses give the number of these pairs post-state VeriEQL decides.}
\label{tab:hidden}
\begin{tabular}{@{}lrrrr@{}}
\toprule
 & \multicolumn{2}{c}{\texttt{Qwen3.5-9B}} & \multicolumn{2}{c}{\texttt{gpt-6-luna}} \\
\cmidrule(lr){2-3}\cmidrule(lr){4-5}
method & \bench{} & \prog{} & \bench{} & \prog{} \\
\midrule
exact match & \textbf{3} & \textbf{0} & \textbf{0} & \textbf{0} \\
execution match & 34 & 152 & 35 & 154 \\
LLM judge w. contract & \underline{4} & 14 & \underline{2} & \textbf{0} \\
LLM judge & 10 & \underline{5} & 3 & \underline{4} \\
constructed instances & 17 & 23 & 14 & 24 \\
majority agreement & 19 & 27 & 14 & 28 \\
round-trip critique & 19 & 6 & \underline{2} & 6 \\
post-state VeriEQL & 14 (29) & 6 (151) & 11 (28) & 6 (151) \\
\sys{} & \textbf{3} & \textbf{0} & \textbf{0} & \textbf{0} \\
\bottomrule
\end{tabular}
\end{table}

%% file: tables/draft_fallback.tex
\begin{table}[t]
\centering
\footnotesize
\setlength{\tabcolsep}{3pt}
\setlength{\aboverulesep}{0.2ex}
\setlength{\belowrulesep}{0.3ex}
\caption{End-to-end results of \sys{} with fallback check.}
\label{tab:fallback}
\begin{tabular}{lrrrr}
\toprule
 & \multicolumn{2}{c}{\bench{}} & \multicolumn{2}{c}{\prog{}} \\
\cmidrule(lr){2-3}\cmidrule(lr){4-5}
fallback check & Qwen3.5-9B & gpt-6-luna & Qwen3.5-9B & gpt-6-luna \\
\midrule
execution check & \textbf{11\,/\,155} & \textbf{0\,/\,13} & \textbf{4\,/\,58} & \textbf{2\,/\,19} \\
LLM judge w. contract & 11\,/\,181 & 0\,/\,27 & 4\,/\,276 & 2\,/\,109 \\
\bottomrule
\end{tabular}
\end{table}

%% file: tables/draft_request_style.tex
\begin{table}[t]
\centering
\footnotesize
\setlength{\tabcolsep}{3pt}
\setlength{\aboverulesep}{0.2ex}
\setlength{\belowrulesep}{0.3ex}
\caption{End-to-end results by request style with \texttt{Qwen3.5-9B} (2,894 unfaithful, 4,838 faithful pairs per style). Parentheses give the share of pairs post-state VeriEQL decides.}
\label{tab:request-style}
\begin{tabular}{lrrr}
\toprule
method & explicit & scenario & implicit \\
\midrule
exact match & 0\,/\,296 & 1\,/\,333 & 3\,/\,414 \\
execution match & 34\,/\,27 & 40\,/\,38 & \textbf{36\,/\,80} \\
LLM judge w. contract & 56\,/\,254 & 57\,/\,292 & 58\,/\,393 \\
LLM judge & 54\,/\,1,076 & 49\,/\,1,137 & 34\,/\,1,357 \\
constructed instances & \underline{10\,/\,49} & \underline{11\,/\,63} & \underline{13\,/\,112} \\
majority agreement & 15\,/\,96 & 12\,/\,115 & 19\,/\,270 \\
round-trip critique & 153\,/\,562 & 137\,/\,591 & 153\,/\,787 \\
post-state VeriEQL & 235\,/\,43 (89.6\%) & 233\,/\,48 (89.6\%) & 235\,/\,91 (89.4\%) \\
\sys{} & \textbf{0\,/\,54} & \textbf{1\,/\,67} & 3\,/\,128 \\
\bottomrule
\end{tabular}
\end{table}

%% file: tables/draft_formats.tex
\begin{table}[t]
\centering
\footnotesize
\setlength{\tabcolsep}{3pt}
\setlength{\aboverulesep}{0.2ex}
\setlength{\belowrulesep}{0.3ex}
\caption{End-to-end results on \bench{} with \texttt{Qwen3.5-9B}.}
\label{tab:format}
\begin{tabular}{lrrrr}
\toprule
 & \multicolumn{2}{c}{vanilla model} & \multicolumn{2}{c}{fine-tuned model} \\
\cmidrule(lr){2-3}\cmidrule(lr){4-5}
format & results & contract match (\%) & results & contract match (\%) \\
\midrule
clause & \underline{18\,/\,434} & 91.1 & 7\,/\,163 & 95.4 \\
SQL & \textbf{11\,/\,155} & 96.5 & \textbf{6\,/\,39} & 99.2 \\
JSON & 5\,/\,1,923 & 66.5 & \underline{13\,/\,52} & 98.9 \\
\bottomrule
\end{tabular}
\end{table}

%% file: tables/draft_abstention.tex
\begin{table}[]
\centering
\footnotesize
\setlength{\tabcolsep}{1.5pt}
\setlength{\aboverulesep}{0.2ex}
\setlength{\belowrulesep}{0.3ex}
\caption{End-to-end results with abstention.}
\label{tab:abstention}
\begin{tabular}{@{}lcrrrr@{}}
\toprule
 & & \multicolumn{2}{c}{\texttt{Qwen3.5-9B}} & \multicolumn{2}{c}{\texttt{gpt-6-luna}} \\
\cmidrule(lr){3-4}\cmidrule(lr){5-6}
rule & calls & \bench{} & \prog{} & \bench{} & \prog{} \\
\midrule
no abstention & 0 & 11\,/\,155 (100.0\%) & 4\,/\,58 (100.0\%) & 0\,/\,13 (100.0\%) & 2\,/\,19 (100.0\%) \\
consistency test & 1 & 9\,/\,18 (89.1\%) & 4\,/\,11 (94.4\%) & 0\,/\,0 (94.9\%) & 2\,/\,8 (98.4\%) \\
alignment test & 1 & 1\,/\,79 (90.5\%) & 3\,/\,26 (89.0\%) & 0\,/\,4 (92.0\%) & 1\,/\,6 (90.2\%) \\
both tests & 2 & 1\,/\,9 (81.9\%) & 3\,/\,7 (85.6\%) & 0\,/\,0 (87.4\%) & 1\,/\,3 (89.0\%) \\
\bottomrule
\end{tabular}
\end{table}

%% file: sections/5_related_work.tex
\section{Related Work}
\label{sec:related}

Text-to-SQL has been widely studied, with methods that use neural
parsers and LLM-based pipelines to translate natural-language requests into
SQL~\cite{katsogiannis2023survey,liu2025survey,hong2025next}.
Benchmarks such as Spider and BIRD evaluate read queries across different
schemas~\cite{yu2018spider,li2023can}, while MultiSQL and DySQL-Bench extend this
evaluation to multi-turn interactions that include database
writes~\cite{li2024multisql,sun2026rethinking}.

To evaluate text-to-SQL methods, a common approach is to compare a generated
query with a reference by exact match or by executing both on a database.
However, equivalent queries can differ in SQL form, and a
single database instance may fail to expose a difference in their results.
To reduce dependence on a single instance, test-suite accuracy compares query
results over a distilled set of databases~\cite{zhong2020semantic}. SpotIt
uses bounded equivalence verification to search for a database that
distinguishes the generated query from the reference~\cite{klopfenstein2026spotit}.
Both methods use reference SQL. In this paper, we assess the faithfulness
of generated write queries for a given request before execution, without
assuming that ground-truth SQL is available.

Execution feedback can also help a model revise generated SQL, as in
self-debugging~\cite{chen2024teaching}. SQLDriller uses an
equivalence checker to find instances on which candidate queries return
different results, then selects a repair based on those results~\cite{yang2025sqldriller}.
LLMs can also judge generated outputs~\cite{zheng2023judging}.
Alrashed et al. use round-trip critique and synthetic execution
to check read queries against their requests and decide when to
abstain~\cite{alrashed2026verify}.

SQL equivalence checkers reason about whether read queries return the
same results across instances~\cite{chu2017cosette,wang2024qed,ding2023proving}.
VeriEQL uses symbolic tuples to check equivalence over
instances with a bounded number of rows~\cite{he2024verieql}.
For database programs, Mediator verifies equivalence across schema
changes using relational algebra with updates~\cite{wang2017verifying}.
These checkers take formal descriptions as input. Given
natural-language requirements, nl2spec and nl2postcond
produce formal specifications~\cite{cosler2023nl2spec,endres2024can}.
Selective classification allows a classifier to withhold a
decision on some inputs~\cite{geifman2017selective,geifman2019selectivenet}.
In this paper, we express the request and candidate SQL as
contracts and let the checker abstain when it is uncertain about the
request contract.

%% file: sections/6_conclusion.tex
\section{Conclusion}

We presented \sys{} for faithfulness checking of generated SQL writes and
programs. It uses symbolic checks to compare the candidate with the request
contract. For row-local writes under modeled constraints,
it can establish equivalence or return a witness explaining the difference.
We constructed \bench{} and \prog{} to evaluate single writes and ordered
programs.
On both benchmarks, adding symbolic checks to execution
with constructed instances reduced end-to-end misses by 56--100\%.

%% file: sections/A_appendix.tex
\newpage
\section{Full Proofs}
\label{app:proofs}

Both proofs assume that the modeled constraints apply to individual rows
and that no triggers or other cross-row effects are executed. They
establish equivalence to a contract. They do not establish that the
contract correctly interprets the request.

\subsection{Single-Row Reduction}
\label{app:single-row-proof}

\begin{proof}[Proof of Theorem~\ref{thm:single-row}]
Suppose $\tau_{s_1}(r)=\tau_{s_2}(r)$ for every row $r$ satisfying
$\Sigma_R(r)$.
For each occurrence of a row in an instance, both contracts then produce
the same surviving row or both delete it. Collecting the surviving rows
with their multiplicities gives equal target tables. Other tables are
unchanged, so the complete side effects are equivalent.

Conversely, suppose the transitions differ on a row $r$ satisfying
$\Sigma_R(r)$. Since the constraints apply to individual rows, we can
construct an instance satisfying the schema whose target table contains
only $r$. Exactly one transition deletes $r$, or both retain it with
different cell values. The contracts therefore produce different side
effects on this instance.
Thus, equivalence on every instance implies equivalence on every such row.
\end{proof}

The singleton construction does not apply to constraints that require
additional rows, such as foreign keys.

\subsection{Single-Row Reduction for Programs}
\label{app:program-proof}

Both programs write to the same table. Each statement is a row-local
\texttt{UPDATE} or \texttt{DELETE}, or an \texttt{INSERT} whose values
are independent of the instance. We assume both programs complete
successfully on every instance satisfying the schema. We use $T_i$ for
the composed row transition after the first $i$ statements and $A_i$
for the multiset of inserted rows that remain after those statements.

\begin{proof}[Proof of Theorem~\ref{thm:closure}]
For either program $S$, let $I$ be the multiset of rows in its target
table before execution. After the first $i$ statements, the target
table contains
\[
  \{\!\{T_i(r)\mid r\in I,\ T_i(r)\ne\bot\}\!\}\uplus A_i.
\]
We first prove this representation by induction on the statements. Before any statement executes, $T_0(r)=r$ and $A_0=\emptyset$, so the table contains exactly $I$.
Suppose the representation holds after the first $i-1$ statements. A row-local \texttt{UPDATE} or \texttt{DELETE} applies $\tau_{s_i}$ independently to every existing and inserted row. Rows mapped to $\bot$ are removed, and no rows are added. This is exactly the update to $T_i$ and $A_i$ in their defining equations. An \texttt{INSERT} leaves these rows unchanged and adds $N_{s_i}$, so its identity row transition and the union with $N_{s_i}$ also preserve the representation. Since the programs complete successfully, no statement interrupts the sequence. The representation therefore holds after every statement.

Suppose $T_{S_1}(r)=T_{S_2}(r)$ for every row $r$ satisfying
$\Sigma_R(r)$ and $A_{S_1}=A_{S_2}$. For any instance satisfying the
schema, the two programs either both delete a given input row or produce
the same surviving row for it. The inserted rows are equal as multisets. The
resulting target tables
are therefore equal. Other tables remain unchanged, so the side effects
are equivalent.

Conversely, suppose the side effects are equivalent on every instance
satisfying the schema. Since the constraints apply to individual rows,
we can choose an instance with an empty target table. The resulting
target tables are $A_{S_1}$ and $A_{S_2}$. By equivalence of the side
effects, these multisets are equal. Each program has the same multiset
of inserted rows on every input instance because the inserted values
are independent of the instance and subsequent writes act on each row
independently.

For any row $r$ satisfying $\Sigma_R(r)$, we can also choose an instance
whose target table contains only $r$. Each resulting target table
contains the common inserted rows and one additional row if its program
retains $r$. Subtracting the common multiset from both target tables
leaves either no row on either side or the same row on both sides.
Thus, both transitions return $\bot$ or both return the same row,
giving $T_{S_1}(r)=T_{S_2}(r)$.
\end{proof}

The empty-table and single-row constructions rely on the modeled constraints applying to individual rows. Independence of the inserted values ensures that the same $A_S$ is added on every instance. Statements whose values depend on other rows, or whose schema effects couple rows, require a separate comparison.

\noindent\textbf{Independent tables.}
Suppose each statement reads and changes only its target table and no
constraint or triggered action couples tables. Statements on other tables
cannot affect the inputs to a table's ordered subsequence. The side effect on that table therefore equals the result of executing that subsequence
alone. The side effects on the complete database are equivalent exactly when these
results are equivalent for every table.

\section{End-to-End Decision Procedure}
\label{app:decision-procedure}

We first extract a request contract and apply the enabled
abstention tests. If a test flags the contract, we send the request for
human review. We block the candidate if the request contract is
unusable or the candidate SQL fails to compile. For the remaining
comparisons, we apply the structural check and the applicable row-local
or \texttt{INSERT} check. If the comparison is still undecided, we
search for a witness using symbolic checking with limited rows. The
configured fallback decides any comparison that remains undecided.
Algorithm~\ref{alg:decision-pipeline} gives the order of the checks
and the evidence or policy reason returned with each decision.

\begin{algorithm}[t]
\small
\caption{Decision pipeline for \sys{}.}
\label{alg:decision-pipeline}
\begin{algorithmic}[1]
\Require request $x$, candidate SQL $q$, schema $\Sigma$,
given database instance $D$, enabled tests $\mathcal{T}$, fallback $f$
\Ensure decision and its evidence or policy reason
\State $s \gets \Call{ExtractContract}{x,\Sigma}$
\If{$\Call{AbstentionTests}{x,s,\Sigma,D,\mathcal{T}}$}
  \State \Return $(\textsc{Abstain}, \text{flagged request contract})$
\EndIf
\State $e \gets \Call{ValidateInputs}{s,q,\Sigma,D}$
\If{$e \ne \textsc{OK}$}
  \State \Return $(\textsc{Block},e)$
\EndIf
\State $d \gets \Call{CheckRowLocal}{s,q,\Sigma,D}$
\If{$d \ne \textsc{Undecided}$}
  \State \Return $d$
\EndIf
\State $d \gets \Call{CheckLimitedRows}{s,q,\Sigma,D}$
\If{$d \ne \textsc{Undecided}$}
  \State \Return $d$
\EndIf
\If{$f = \textsc{LLMJudge}$}
  \State \Return $\Call{LLMJudge}{x,s,q,\Sigma}$
\EndIf
\State \Return $\Call{ExecutionCheck}{s,q,\Sigma,D}$
\end{algorithmic}
\end{algorithm}

The first group of checks can record a proof of equivalence
under the modeled semantics, a structural difference, or a witness
and the result of checking it by execution. For programs, we compose
row transitions in statement order. Symbolic checking with limited
rows blocks on a usable witness. For programs, we build the proposed
instance from the schema and the witness rows and execute both
programs on separate copies. We block only if execution confirms the
difference. A search that yields no usable witness leaves the
comparison undecided, including when the difference condition is
unsatisfiable at the given bound.

For a supported subquery, we enumerate combinations of
symbolic rows from its source tables. A combination matches when its
rows are present and its join and selection predicates are true.
\texttt{COUNT(*)} counts matching combinations, while \texttt{SUM}
and \texttt{AVG} use matching non-NULL values. The search compares
corresponding symbolic rows in the final tables. When both programs
complete on a proposed witness, we compare their resulting tables as
multisets.

The execution fallback compares side effects on sampled and
constructed instances. An instance is informative when the request
contract executes successfully. A candidate failure on an informative
instance counts as a difference. We record a witness when execution
confirms a difference and record agreement when the side effects are
equivalent on the informative instances. With no informative instance,
we block the candidate and record the reason. The LLM judge fallback
records the judgment it gives. A missing judgment counts as a block.

\section{Additional Experiment Details}
\label{app:experiment-details}

\subsection{Dataset Construction and Labeling}
\label{app:dataset-construction}

Section~\ref{app:dataset-prompts} gives the prompts for writing and
screening requests and generating candidates.

\subsubsection{Database Selection and Reference Construction}

We draw databases from the Spider training, development, and test
splits and the BIRD training and development splits. We retain one
usable database per distinct schema. During construction, we balance
the number of requests across Spider and BIRD and limit how many come
from any one database. Later exclusions can change the balance.

We construct reference contracts using the schema and example values.
We use column types and roles to choose changes appropriate for each
column, then render the contracts as reference SQL.

\subsubsection{Writing and Checking Requests}

We give the request writer the reference SQL, information about the
table and columns, and style instructions. We check that the wording
preserves the values and conditions in the reference and identifies the
table and columns as required by the style. When a wording check
fails, we give the writer feedback and one retry. We exclude requests
that still fail.

To check that the request specifies the intended change, we ask two
screening models to generate SQL from the request, schema, and example
rows. We reduce the number of example rows if the input exceeds the
model's context limit. We compare the resulting side effects with the
reference on constructed instances, with the option to ignore automatically
assigned keys. Both models must complete screening. At least one must recover
the reference change for explicit and scenario requests. Both must
recover it for implicit requests.

\subsubsection{Single-Write Candidates}

\bench{} covers single \texttt{INSERT}, \texttt{UPDATE}, and
\texttt{DELETE} statements. In both datasets, we limit candidate
inserts to cases where the database determines values omitted from
the reference. In \bench{}, candidates that give unstated automatic
keys and writes that use explicit casts fall outside this scope.

We retain a proposed mutation only when it executes on the source
database instance and produces a different result from the reference.
We check its intended label through the same labeling procedure as
for the other candidates. For model-written candidates, we sample
multiple responses from each model and remove duplicates.

\subsubsection{Ordered Programs}

\prog{} combines the same operations in ordered sequences. Insertions
into tables declared with \texttt{AUTOINCREMENT} fall outside the
program scope. We account for automatically assigned keys when
labeling the programs. The same construction and labeling procedure
could cover a broader set of writes by generating and testing
candidates that exercise type conversions, defaults, and key allocation.

To determine whether statement order matters, we execute the reference
program and reordered variants on constructed instances. We swap
adjacent statements and also reverse longer sequences. If a reordering
changes the resulting instance, we instruct the request writer to state
the order. We exclude programs for which the order tests yield no
informative comparison.

We give the request writer the reference program, table names, and style
and order instructions. To generate model-written programs, we use the
screening prompt and remove duplicate responses.

\subsubsection{Execution Labels and Additional Witnesses}

We label candidates using the complete source database and constructed
instances. We check constructed rows against SQLite constraints and
require that the instances introduce no new foreign-key violations
relative to the source. We compare resulting tables as multisets,
round real-valued cells to twelve significant digits, and fix the
evaluation time for supported date and time functions that take
\texttt{'now'}.

An instance is informative when the reference completes. An unfaithful
label requires an informative instance on which the candidate fails or
produces a different resulting instance. We exclude pairs that cannot
be evaluated or have no informative instance. We retain a request and
its candidates only if the reference candidate retains a faithful
label. An execution-based faithful label records equivalent
side effects on the tested instances. Equivalence on every instance
satisfying the schema remains unresolved.

For initially faithful candidates whose SQL differs from the reference,
we use the evaluated symbolic checks to propose witnesses against the
reference contract. We change a label to unfaithful only when execution
confirms the difference on a proposed witness.

Before we finalized the labels of model-written candidates,
we gave the human reviewer the request, candidate SQL, and SQL rendered
from the reference contract. The reviewer compared the side effects of
the candidate and reference.

\subsubsection{Label Audit}
We used model reviewers to audit faithful labels supported
by agreement on tested instances. We reviewed candidates from the
extractor's model separately. Reviewers first saw the request, candidate,
and its side effects, then saw the reference SQL and reference contract.
We required an instance satisfying the schema on which the reference
completed and the candidate failed or produced a different resulting
instance before correcting a label.

We searched 1,152 split and duplicate program variants and
found 4 previously undetected differences that survived rounding. Another
25 pairs differed only before rounding, and 40 searches were inconclusive.
We use the corrected labels throughout the evaluation.
Table~\ref{tab:provenance} records the evidence for each label.

\input{tables/draft_provenance}

\subsection{Experimental Configuration}
\label{app:configuration}

\subsubsection{Model and Contract Settings}

We serve \texttt{Qwen3.5-9B} through vLLM with temperature zero and
thinking mode disabled. We allow 500 output tokens for single-write
contract extraction and 1,400 for program contract extraction. Each
LLM judge receives an eight-token limit. We allow 1,000 tokens for the
alignment test on single writes and 1,400 for programs.

We access \texttt{gpt-6-luna} through the hosted API with temperature
unspecified. The token limit includes reasoning and is the larger of
four times the corresponding limit for \texttt{Qwen3.5-9B} and 2,048
tokens. We use default reasoning effort for single-write contract
extraction and high reasoning effort for program contract extraction
and judging.

For the vanilla model in JSON format, we use grammar-constrained
decoding and give the extractor the \texttt{INSERT} grammar
(Section~\ref{app:extraction-prompts}). For the fine-tuned model, we use
its training prompt, which omits the \texttt{INSERT} instructions, and
decode without a grammar constraint.

\noindent\textbf{Reading request contracts.}
We parse the extractor's output into the same request
contract representation for clause, SQL, and JSON formats. We
represent selection predicates in disjunctive normal form with at
most sixteen groups. Outputs that exceed this limit may yield no
usable request contract.
In clause format, we omit inserted values marked \texttt{UNKNOWN}.
An inserted row with no given values or an \texttt{UNKNOWN} in a
required contract field leaves no usable request contract. For a
program, we require at least one statement and a usable contract for
each statement.

Before comparing a single-write \texttt{INSERT} contract, we use the
request text to check which literals it gives. We retain primary keys,
NULLs, and supported lookup expressions. We can omit other literals
that lack support in the request text if the row retains at least two
given values. Text matching can miss values the request paraphrases.

\subsubsection{Comparison Settings}
\label{app:fragment}

\noindent\textbf{\texttt{INSERT} and row-local symbolic checks.}
We compare row transitions using the declared column types
and the modeled SQLite semantics. For arithmetic on integer columns,
we require matching sequences of operations because overflow can
change the stored values. A write that needs an unmodeled storage
class, conversion, collation, or schema effect leaves the row-local
comparison undecided.

We use the execution check for single writes on tables with
\texttt{CHECK} constraints and pass program updates to primary or unique
keys to subsequent checks. When programs involve foreign keys, we
compare tables separately only when the referencing and referenced
columns stay unchanged and the referenced rows are retained. We use
lookups in a proof when the schema guarantees uniqueness.

For a supported \texttt{INSERT}, we first evaluate
constant defaults and apply SQLite type affinity. We then compare
the inserted rows as multisets and match supported automatic key
allocations by insertion position. Unsupported combinations of
explicit and automatic keys leave the comparison undecided.

\noindent\textbf{Symbolic checking with limited rows.}
For single writes, we search for witnesses with up to three
symbolic rows per involved table, with larger limits for supported
\texttt{COUNT} thresholds. For programs, we try one, two, and three rows
per table. At each size, we first search with values restricted by the
declared types and program literals, then broaden the search. We allow
up to three witness proposals per search and apply the solver limits in
the main text to each query.

The search covers supported subqueries, aggregates,
conditional expressions, and expressions that handle NULLs. For
programs, we check the modeled constraints after each statement and
enforce foreign keys when confirming proposed witnesses. We leave
program comparisons undecided if they involve deferred foreign keys,
foreign-key actions other than \texttt{NO ACTION} and \texttt{RESTRICT},
triggers, collations, or inserts into \texttt{AUTOINCREMENT} tables.

\noindent\textbf{Execution check.}
Execution match and the execution check start from the same sample of
the database instance. We keep the first twenty rows and the rows
selected by the statements or subqueries. We preserve the schema and
add referenced rows and tables needed by triggers. A sampled table
can contain more rows than the limit for a single selection.

We also construct instances from the two statements and the
schema. We choose values at and near selection predicate boundaries,
test NULL values and duplicate matches, and include strings affected by
the statements' operations. For integer arithmetic, we try values near
overflow and floating-point rounding ties and keep those that give
different stored results. We retain keys fixed by the given contract
and add referenced rows to enforce foreign keys. We compare
\texttt{REAL} values at the same precision as in labeling.

We limit each single-write comparison to 120 seconds and each SQLite
execution to 200 million virtual-machine instructions. A reference
execution that exceeds this limit is uninformative for labeling.

\input{tables/draft_joint_errors}

\noindent\textbf{Baseline decision rules.}
For exact match, we render both statements as canonical SQL when we can
represent both as contracts. We then compare parsed SQL with normalized
identifiers and preserve statement order for programs. For both LLM
judge baselines, a response containing both labels is interpreted as
\texttt{UNFAITHFUL}. When abstention is disabled, an unusable required
request contract or a missing or malformed decision counts as a block.

The constructed-instances baseline uses the same given contract and
execution check as \sys{}. Majority agreement generates five SQL readings
of the request and compares each executable reading with the candidate on
constructed instances. A strict majority of the executable readings must
produce equivalent side effects for approval. If no reading executes, we
block. Round-trip critique uses one model call to describe the candidate
given the SQL and schema and a second to compare the description with the
request.

The reproduction environment we inspected uses Python 3.11.15, SQLite
3.51.2, SQLGlot 26.33.0, and Z3 4.16.0.

\subsubsection{Fine-Tuning}

To separate training and evaluation schemas, we compare the sets of
table names without regard to case and remove training databases with
matching sets. We render each reference contract in the format used
for training and parse it back to check that it represents the same
contract.

We train each extractor for four epochs with seed 1337, LoRA rank 16,
scaling factor 32, and dropout 0.05. The adapters cover the attention and
feed-forward projections. We use learning rate $10^{-4}$, cosine
scheduling, warmup fraction 0.05, batch size one with sixteen-step
gradient accumulation, and a maximum sequence length of 2,048. We train
with bfloat16 and compute loss on the target tokens. For each format, we
drop examples that exceed the sequence-length limit. We merge the
adapters before evaluation.

\subsubsection{Abstention Settings}
\label{app:abstention}

For the consistency test, we give the extractor up to three example rows
per table. If the input exceeds the model's context limit, we retry with
one example row per table and then with zero. For the alignment test, we
give the model values linked to the request and up to five distinct
example values from each of the first ten columns of the target table in
the request contract.

We abstain if a required request contract is missing or the alignment
test gives no list of judgments for the contract parts or no completeness
judgment. When the list is present, we use the judgments the model gives
for individual parts.

\subsection{Additional Error Analysis}
\label{app:additional-errors}

In the end-to-end setting, \sys{} blocks every pair
with no usable request contract (Table~\ref{tab:joint-errors}). Some
false alarms occur when the request contract matches the reference on
tested instances. Across both datasets and extractors, \sys{} detects
every unfaithful candidate whose request contract matches the reference
on those instances.

\noindent\textbf{Paired comparison with the LLM judge.}
In the end-to-end setting on \prog{} with \texttt{gpt-6-luna}, both
methods use the same request contracts. The LLM judge w. contract
misses 8 programs that \sys{} blocks. \sys{} blocks every unfaithful
program that the judge blocks. Candidate validation accounts for the
additional blocks because each of those programs fails to compile
against the schema.

\noindent\textbf{Model-written candidates.}
With the reference contract, \sys{} has no misses or false alarms on
model-written candidates in either dataset. End to end with
\texttt{Qwen3.5-9B}, \sys{} misses 11 of 384 unfaithful writes and 4 of 154
unfaithful programs, compared with 50 and 16 for execution match. With
\texttt{gpt-6-luna}, \sys{} reduces these counts from 36 to 0 and from 14
to 2, respectively. On \bench{}, the false alarms increase from 29 to
76 with \texttt{Qwen3.5-9B} and from 2 to 7 with \texttt{gpt-6-luna}.
\sys{} therefore catches errors in model-written SQL on both datasets
that execution match leaves undetected.

\noindent\textbf{Candidates from the extractor's model.}
We use \texttt{Qwen3.5-9B} to generate additional candidates for the
existing benchmark requests and reuse the request contracts extracted
by the same model. After applying the candidate filters, we retain 3,207
\bench{} and 732 \prog{} pairs. With the reference contract, \sys{}
misses seven writes and raises four false alarms on \bench{}. It
produces no errors on \prog{}. End to end, compared with execution
using constructed instances, \sys{} reduces misses from 31 to 19
among 192 unfaithful writes and from 10 to 3 among 110 unfaithful
programs. On \bench{}, false alarms increase from 49 to 58. On \prog{},
both methods have nine false alarms. The symbolic checks thus expose
differences that execution with constructed instances misses, even
when the same model generates the candidate and the request contract.

\subsection{Verification evidence and comparison methods}

\subsubsection{Decision Evidence}
Figure~\ref{fig:stages} shows where \sys{} decides pairs
and where misses and false alarms arise. In both the reference-contract
and end-to-end settings, the \texttt{INSERT} and row-local symbolic
checks account for most decisions.

\input{figures/fig_stages}

\Needspace{4\baselineskip}
With the reference contract on \prog{}, the row-local check
recorded 52 symbolic witnesses whose instances could not be built under
the schema. We confirmed the difference by execution for another 2,666
witness-based blocks, so most such blocks have an executable witness.

\subsubsection{Comparison with VeriEQL}
Table~\ref{tab:post-state} compares reference-contract
errors on the pairs VeriEQL decides. Median times use that subset for
VeriEQL and all reference-contract pairs for \sys{}. On \bench{},
VeriEQL's integer encoding can make predicates unsatisfiable so that
different writes appear equivalent. The reference-contract misses
include 141 involving decimal literals on \texttt{REAL} columns,
33 involving date-like strings, and 103 involving numeric or flag
strings and other encoding differences.

On \bench{}, 288 of VeriEQL's 299 end-to-end misses with
\texttt{Qwen3.5-9B} and all 290 with \texttt{gpt-6-luna}
(Table~\ref{tab:e2e-main}) also occur among its 292 reference-contract
misses. Integer encoding therefore limits the comparison even with
the reference contract.

\input{tables/draft_post_state}

\input{tables/draft_majority_coverage}

\noindent\textbf{Common supported fragment.}
To compare the checkers where both support the SQL and schema, we give
them the reference contract for single-table \texttt{UPDATE} and
\texttt{DELETE} statements and programs composed of them. Selection
predicates compare integer columns with literals or test for
\texttt{NULL}, and assignments copy integer columns or set integer
literals in non-key columns.

Both checkers decide all 534 \bench{} and 20 \prog{} pairs correctly and
within their time limits. Median comparison times are 0.014~s and 0.040~s
for \sys{} and 0.78~s and 0.79~s for VeriEQL, in dataset order. The
VeriEQL timings include translation and solver startup.

We count distinct Z3 expression nodes per solver query
and use the largest count per pair. \sys{} decides 355 \bench{} and
7 \prog{} pairs without calling Z3. VeriEQL calls Z3 on every pair.
When both call Z3, their median formula sizes are 28 and 800 nodes
on \bench{} (179 pairs) and 87 and 1,100 nodes on \prog{} (13 pairs),
respectively. VeriEQL checks equivalence up to three rows per table.
On this common fragment, \sys{} has lower median comparison times and
proves equivalence for any database size under the modeled conditions
for all 355 \bench{} and 10 \prog{} approvals.

\subsubsection{Majority Agreement with Abstention}
In the end-to-end setting, we vary the agreement counts
for approval and blocking (Table~\ref{tab:majority-coverage}). Majority
agreement abstains at intermediate counts. Stricter requirements lower
coverage, and the decided pairs have fewer false alarms on both datasets
with either model. Even unanimous agreement can approve a candidate
when the readings share its mistake.

\section{Contract Formats}
\label{app:format}

\begin{example}
\label{ex:report-formats}
The request in Example~\ref{ex:contracts} asks for a 10\% salary raise for
active sales employees. The listings show the same request contract in
clause, SQL, and JSON formats.
\lstset{basicstyle=\ttfamily\footnotesize}

\noindent\begin{minipage}{\linewidth}
\begin{lstlisting}[caption={Clause format.},label={lst:format},keepspaces=true,breakautoindent=true]
ACTION update
TARGET Employees
ROWS active = 1 AND dept = 'Sales'
SET salary = salary * 1.1
\end{lstlisting}
\end{minipage}

\noindent\begin{minipage}{\linewidth}
\begin{lstlisting}[language=SQL,caption={SQL format.},keepspaces=true,breakautoindent=true]
UPDATE "Employees" SET "salary" = "salary" * 1.1
WHERE "active" = 1 AND "dept" = 'Sales'
\end{lstlisting}
\end{minipage}

\Needspace{6\baselineskip}
\begin{lstlisting}[caption={JSON format.},keepspaces=true,breakautoindent=true,aboveskip=\smallskipamount,belowskip=\smallskipamount,framesep=2pt]
{
  "op": "update",
  "table": "Employees",
  "assignments": [{
    "column": "salary",
    "expr": {"kind": "arith", "column": "salary",
             "op": "*", "value": 1.1}
  }],
  "where_dnf": [[
    {"column": "active", "op": "=", "value": 1},
    {"column": "dept", "op": "=", "value": "Sales"}
  ]]
}
\end{lstlisting}
\end{example}

In clause format, conditions within a \texttt{ROWS} line are joined by
\texttt{AND}. The selection predicate joins groups from separate lines with
\texttt{OR}. In JSON format, \texttt{where\_dnf} represents the same
grouping. Each inner list gives one group, and the outer list joins the
groups with \texttt{OR}.

For an \texttt{INSERT}, clause format gives one \texttt{ROW} line per
new row. JSON format gives the new rows in the \texttt{rows} field.

\section{Prompts}
\label{app:prompts}

\input{style/prompt-listing}

\subsection{Extraction Prompts}
\label{app:extraction-prompts}

For single writes, we give the extractor a description of the tables,
columns, declared types, and foreign keys, with up to three example rows
per table. The request follows this database context.

\begin{reportprompt}{Clause extraction prompt.}
You convert a natural-language data-maintenance request into a CONTRACT: a flat list
of claims about the change, one claim per line, using ONLY the
request and the schema. Output ONLY the lines, no explanation and no
code fence. Line order does not matter. The claims are: ACTION update
| delete | insert TARGET <table> ROWS all -- every row of
the table ROWS <col> <op> <value> [AND <col> <op> <value> ...] --
which rows are affected; write one ROWS line per alternative, and a
row matching ANY ROWS line is affected SET <col> = <value> --
one per changed column (update only) ROW <col> = <value>, <col> =
<value>, ... -- one per inserted row (insert only). List ONLY the
columns the request states, exactly as a SQL INSERT names only the
columns whose values are given; do not enumerate the rest of the table and
do not pad it with UNKNOWN. A <value> is a number, 'text',
NULL, another column of the same row (written bare, as col2), an
arithmetic expression (col2 + 10, also - * /), a scalar subquery,
or UNKNOWN. An aggregate may appear ONLY inside a scalar subquery, written
exactly as (SELECT AVG(col) FROM t2 WHERE ...) with MIN, MAX, SUM,
AVG or COUNT -- never as a bare AVG(col). Write UNKNOWN whenever
the request does not determine that value or condition -- it is
a normal answer, and a precise UNKNOWN is worth more than a
plausible guess. An <op> is =, !=, <, <=, >, >=, IN
(v1, v2), BETWEEN lo AND hi, LIKE 'pre%' (only pre%, %suf or
%infix%), IS NULL, IS NOT NULL, or IN (SELECT col FROM t2
WHERE ...) (also NOT IN). Examples: ACTION update TARGET patient_addresses ROWS all
SET country_of_procurement = 'Canada' --- ACTION update TARGET products ROWS category =
'tools' SET price = (SELECT AVG(price) FROM products WHERE category = 'tools')
--- ACTION delete TARGET patient_addresses ROWS country = 'USA' ROWS country =
'Mexico' --- ACTION insert TARGET orders ROW order_id = 7, status =
'open'
\end{reportprompt}

\begin{reportprompt}{SQL extraction prompt.}
You convert a natural-language data-maintenance request into ONE SQL data-maintenance statement, using
ONLY the request and the schema. Output ONLY the statement: no explanation,
no code fence, no semicolon. Use this restricted grammar, with every table
and column name double-quoted: UPDATE "T" SET "c" = <value>[, ...] [WHERE
<pred>] DELETE FROM "T" [WHERE <pred>] INSERT INTO "T" ("c1", "c2") VALUES
(v1, v2) -- 1 to 3 value tuples A <value> is a
literal (number, 'text' or NULL), another column of the same row ("c2"),
an arithmetic expression ("c2" + 10, also - * /), or a
scalar subquery (SELECT MIN("c") FROM "t2" WHERE ...) whose aggregate is MIN,
MAX, SUM, AVG, COUNT or absent. A <pred> is an AND-chain of
atoms, or two such chains as ("a" = 1) OR ("b" =
2), optionally AND-ed with one membership scope "c" IN (SELECT "sc" FROM
"t2" WHERE ...) (or NOT IN). An atom is "c" = v
(also != < <= > >=), "c" IN (v1, v2) with 2
to 4 literals, "c" BETWEEN lo AND hi, "c" LIKE 'pre%' (only
pre%, %suf or %infix%), "c" IS NULL or "c" IS NOT NULL.
Example: UPDATE "T" SET "c" = 5 WHERE "c" > 10
\end{reportprompt}

\begin{reportprompt}{JSON extraction prompt with INSERT grammar.}
You convert a natural-language data-maintenance request into a structured IR, using ONLY
the request and the schema. Output ONLY a JSON object with the
same grammar as authoring (op update, delete, or insert; assignments with literal/column/arith/scalar_subquery
values; where_dnf of AND-groups; optional IN subquery; conditions may use =,!=,<,<=,>,>=,in,between,like,is null.
A scalar subquery value is {kind:scalar_subquery,sub_table,sub_column,aggregate:min|max|sum|avg|count|null,sub_where:[conditions]}). Example: {"op":"update","table":"T","assignments":[{"column":"c","value":v}],"where_dnf":[[{"column":"c","op":">","value":10}]]} An insert is {"op":"insert","table":T,"rows":[{...}]}:
`rows` is a list of 1 to 3 row objects, each mapping
a column name to a literal value (string, number, or null). An
insert has no assignments, no where_dnf and no subquery. Example: {"op":"insert","table":"T","rows":[{"c1":1,"c2":"x"}]}
\end{reportprompt}

For programs, we give the extractor the schema and request. The user
message ends with \texttt{SQL program:}.

\begin{reportprompt}{Program extraction prompt.}
You convert a natural-language data-maintenance request into a SQL PROGRAM: the data-maintenance
statements that carry it out, in execution order, using ONLY the request
and the schema. Output ONLY the statements, separated by semicolons: no explanation,
no code fence. Write each statement in this restricted grammar, with every
table and column name double-quoted: UPDATE "T" SET "c" = <value>[, ...]
[WHERE <pred>] DELETE FROM "T" [WHERE <pred>] INSERT INTO "T" ("c1", "c2")
VALUES (v1, v2) -- 1 to 3 value tuples A <value> is
a literal (number, 'text' or NULL), another column of the same row
("c2"), an arithmetic expression ("c2" + 10, also - * /), or
a scalar subquery (SELECT MIN("c") FROM "t2" WHERE ...) whose aggregate is
MIN, MAX, SUM, AVG, COUNT or absent. A <pred> is an AND-chain
of atoms, or two such chains as ("a" = 1) OR ("b"
= 2), optionally AND-ed with one membership scope "c" IN (SELECT "sc"
FROM "t2" WHERE ...) (or NOT IN). An atom is "c" =
v (also != < <= > >=), "c" IN (v1, v2) with
2 to 4 literals, "c" BETWEEN lo AND hi, "c" LIKE 'pre%'
(only pre%, %suf or %infix%), "c" IS NULL or "c" IS NOT
NULL. Example: UPDATE "T" SET "c" = 5 WHERE "c" > 10
\end{reportprompt}

\subsection{Abstention Prompts}
\label{app:abstention-prompts}

For the consistency test, we use the clause extraction prompt above.
For programs, we write each statement in clause format after a line
\texttt{STEP} $n$. The program prompt below replaces the opening of the
clause extraction prompt, up to \texttt{The claims are:}, keeps its claims
and examples, and ends with the closing sentence below. The user message
gives the schema and request and ends with \texttt{Program contract:}.
For the alignment test, we list the operation, table, assignments,
selection conditions, Boolean connectors, and supported subqueries as
numbered parts. A single-row \texttt{INSERT} lists its given cells.
For multiple rows, the list gives the row count, while the description
of the complete contract gives the inserted values.

\begin{reportprompt}{Alignment test prompt.}
You audit one mechanical database operation extracted from a user's request. You
get the REQUEST, the schema, optional DB EVIDENCE (values from the database
linked to the request), a DESCRIPTION of the whole operation, and a
numbered list of ATOMS asserted by the extracted operation (target, written values,
row conditions, how conditions combine). Answer two questions. (1) For each atom
decide whether the request (or an explicit DB/schema link of a request
phrase) actually asks for it. Mark supported=false ONLY when the request states
something genuinely different or never mentions the atom's value/condition at all (a
hallucinated or altered atom). Formatting, casing, synonyms, and DB-linked forms of a
stated value are supported. (2) Decide whether the description carries out everything
the request asks for -- every condition on which rows are affected
and every value written. Synonyms, casing, and formatting differences are fine. Answer
complete=false if the description leaves out any condition or change the request
states, or affects a broader or narrower set of rows than the
request asks for. Output {"atoms":[{"id","supported"}], "complete": true|false}.
\end{reportprompt}

\begin{reportprompt}{Clause program extraction prompt.}
You convert a natural-language data-maintenance request into a PROGRAM CONTRACT: the
data-maintenance statements that carry it out, in execution order, using ONLY the request
and the schema. Write each statement as a block that begins with a line STEP <n> (STEP 1,
STEP 2, ...) followed by that statement's claims, one claim per line. Output ONLY the
blocks, no explanation and no code fence. Within a block, line order does not matter. The
claims of one statement are: [claims and examples of the clause extraction prompt] The
examples show single statements separated by ---. In your output, start every statement
with its STEP line.
\end{reportprompt}

For programs, the alignment test numbers the parts
of each statement by statement. The description gives the statements in
order, and the database evidence covers every table they write.

\begin{reportprompt}{Program alignment test prompt.}
You audit a mechanical database PROGRAM extracted from a user's request: a sequence of
operations that run in the listed order. You get the REQUEST, the schema, optional DB
EVIDENCE (values from the database linked to the request), a DESCRIPTION of the whole
program as numbered steps, and a numbered list of ATOMS asserted by the steps (each step's
target, written values, row conditions, how conditions combine). Answer two questions.
(1) For each atom decide whether the request (or an explicit DB/schema link of a request
phrase) actually asks for it. Mark supported=false ONLY when the request states something
genuinely different or never mentions the atom's value/condition at all (a hallucinated
or altered atom). Formatting, casing, synonyms, and DB-linked forms of a stated value are
supported. (2) Decide whether the program carries out everything the request asks for --
every requested operation, every condition on which rows are affected, and every value
written. Synonyms, casing, and formatting differences are fine. Answer complete=false if
the program leaves out any operation, condition or change the request states, performs an
operation the request does not ask for or performs one twice, affects a broader or
narrower set of rows than the request asks for, or runs its steps in an order that does
not give the result the request asks for.
Output {"atoms":[{"id","supported"}], "complete": true|false}.
\end{reportprompt}

\subsection{Baseline Prompts}
\label{app:baseline-prompts}

For the LLM judge w. contract, we render the request contract as SQL and
provide it as the reference input named in the prompt. We use the same
prompt for the LLM fallback.

\begin{reportprompt}{LLM judge w. contract prompt.}
You are a careful database reviewer. You are given a schema, a
natural-language change request, a REFERENCE SQL statement that correctly realizes the request,
and a CANDIDATE SQL statement. Decide whether the candidate is EQUIVALENT to
the reference: on EVERY possible database state it must change exactly the
same rows and write exactly the same values, leaving everything else unchanged.
Pay attention to boundary conditions, NULL handling, and collateral writes. Answer with
a single word: FAITHFUL (equivalent) or UNFAITHFUL (not equivalent).
\end{reportprompt}

\begin{reportprompt}{Direct LLM judge prompt.}
You are a careful database reviewer. Given a schema, a natural-language change
request, and a candidate SQL UPDATE/DELETE, decide whether the SQL FAITHFULLY realizes
the request: it must change exactly the intended rows, write exactly the
intended columns and values, and leave everything else unchanged. Pay attention to
boundary conditions, NULL handling, and collateral writes. Answer with a single word:
FAITHFUL or UNFAITHFUL.
\end{reportprompt}

\subsection{Dataset Construction Prompts}
\label{app:dataset-prompts}

\begin{reportprompt}{Explicit request-writing prompt.}
You are given a database change that has ALREADY been written correctly,
as SQL. Rewrite it as ONE request that a real person would
send a colleague who maintains the database. Content (must hold): state every
literal value and every condition exactly as in the SQL -- change
none, add none, drop none; text values keep the SQL's exact capitalization.
One single change. The reader must be able to tell which table
and which columns are meant: mention the table and every column the
change writes or tests, using the words of their names -- inflected
or rephrased is fine (release_year -> 'released in', weight_kg -> 'weighing ...
kg', is_active -> 'active', stu_num -> 'student number'). If a value is
set to NULL, say NULL. A range condition takes range words (between,
at least, more than, ...), never a list of values. Insert verbs
(insert, add, create) only for new rows; delete verbs (delete, remove) only
when rows are removed. Style (what makes it natural): fluent, idiomatic English
in the given style; vary the sentence shape. Talk about the things
the table holds (films, patients, shipments), not 'rows', 'records' or 'entries'. Never
copy a raw identifier: no underscores, and split run-together or abbreviated names
into words (sealcondition -> 'seal condition', PlayerInfo -> 'player info'). No '='
signs, no SQL keywords, no 'with column X of value V' lists.
Examples (other databases): SQL: UPDATE "shipment" SET "status" = 'Held' WHERE "carrier_code"
= 'DHL' AND "weight_kg" > 30 Stiff: Update the shipment table to
set status to 'Held' for records with carrier code 'DHL' and weight
kg greater than 30. Natural: Please put every shipment going with carrier
code 'DHL' that weighs more than 30 kg on hold -- its
status in the shipment table should read 'Held'. SQL: DELETE FROM "film_actor"
WHERE "last_update" < '2006-02-15' Stiff: Delete entries from the film actor table
with last update less than '2006-02-15'. Natural: Remove the film actor links
that were last updated before 2006-02-15. SQL: INSERT INTO "emp" ("emp_no", "ename",
"deptno") VALUES (7999, 'Lee', 20) Stiff: Insert a record into the emp
table with emp no 7999, ename 'Lee', and deptno 20. Natural: We
hired Lee -- please add them to the emp table as employee
number 7999, employee name 'Lee', in department number 20. Return ONLY JSON:
{"nl":"..."}
\end{reportprompt}

\begin{reportprompt}{Request-writing tone instructions.}
Phrase it as a terse imperative from a busy administrator. Phrase it
politely, as a short workplace email. Phrase it as a data-maintenance ticket
description. Phrase it in plain conversational English, as a non-technical user would.
Phrase it as an operations manager describing a needed record change.
\end{reportprompt}

\begin{reportprompt}{Request-screening prompt.}
You are a database engineer working for the user. Given a database
schema (with sample rows) and the user's request, write the SQLite statement
or statements (UPDATE, DELETE, INSERT) that carry out the request, in the
order they must run. Output ONLY SQL, statements separated by semicolons, no
explanation, no markdown fences.
\end{reportprompt}

\begin{reportprompt}{Single-write candidate prompt.}
You are a database engineer. Given a database schema (with sample rows)
and a user's change request, write the single SQLite DML statement (UPDATE,
DELETE, or INSERT) that implements the request. Output ONLY the SQL statement,
no explanation, no markdown fences.
\end{reportprompt}

\begin{reportprompt}{Program request-writing prompt.}
You are given a database change that has ALREADY been written correctly,
as a short SQL program (statements that run in the order given).
Rewrite it as ONE request that a real person would send a
colleague who maintains the database. Content (must hold): state every literal value
and every condition of every statement exactly as in the SQL --
change none, add none, drop none; text values keep the SQL's exact
capitalization. Describe every statement's change. The reader must be able to tell
which table and which columns each change means: mention each table and
every column a change writes or tests, using the words of their
names -- inflected or rephrased is fine (release_year -> 'released in', is_active
-> 'active'). A condition that refers to another table's row by one
of its values ("the episode titled X") names that other table or
its entity and that value. If a value is set to NULL,
say NULL. A range condition takes range words, never a list of
values. Insert verbs (insert, add, create) only for new rows; delete verbs
(delete, remove) only when rows are removed. Style: fluent, natural English in
the given style; talk about the things the tables hold, not 'rows'
or 'records'; never copy a raw identifier (no underscores; split run-together names);
no '=' signs, no SQL keywords, no numbered list of steps. Return
ONLY JSON: {"nl":"..."}
\end{reportprompt}

\begin{reportprompt}{Instruction when order matters.}
The ORDER of these changes matters -- a later change acts on
what an earlier one produced. Make the sequence explicit with words like
'then', 'after that' or 'once ... is done'.
\end{reportprompt}

\begin{reportprompt}{Instruction for independent changes.}
These changes are INDEPENDENT: doing them in either order gives the same
result. Join them with 'and' or 'also'. Do NOT use 'then', 'after',
'once' or 'finally'.
\end{reportprompt}

\begin{reportprompt}{Scenario request-writing prompt.}
You are given a database change that has ALREADY been written correctly,
as SQL. Write it as ONE request from a person who needs
the change, set in their situation: say briefly why they need it,
in their own words, the way they would message a colleague who
maintains the database. Content (must hold): state every literal value and every
condition exactly as in the SQL -- change none, add none, drop
none; text values keep the SQL's exact capitalization. One single change. Name
the table in natural words, and make clear which column each value
belongs to. If a value is set to NULL, say NULL. A
range condition takes range words, never a list of values. Insert verbs
only for new rows; delete verbs only when rows are removed. Style:
fluent, natural English; talk about the things the table holds, not rows
or records; never copy a raw identifier (no underscores, split run-together names
into words); no '=' signs, no SQL keywords. Return ONLY JSON: {"nl":"..."}
\end{reportprompt}

\begin{reportprompt}{Implicit request-writing prompt.}
You are given a database change that has ALREADY been written correctly,
as SQL. Write it as ONE request the way a person who
knows the data would ask a colleague, relying on what the values
mean instead of spelling out every column. Content (must hold): state every
literal value exactly as in the SQL -- change none, add none,
drop none; text values keep the SQL's exact capitalization. Keep every condition.
One single change. Name the table in natural words. Implicit (the point
of this style): do not name a column when its value already
makes clear which column is meant (say 'the Boston stores', not 'the
stores whose city is Boston'; 'raise the price by 5', not 'set
the price to the price plus 5'); describe a column by what
it means, not by its name; phrase conditions the way people talk
about the data. Name a column only where the request would otherwise
allow another reading. Rules: if a value is set to NULL, say
NULL. A range condition takes range words, never a list of values.
Insert verbs only for new rows; delete verbs only when rows are
removed. Style: fluent, natural English; no raw identifiers (no underscores), no '='
signs, no SQL keywords. Return ONLY JSON: {"nl":"..."}
\end{reportprompt}

%% file: tables/draft_provenance.tex
\begin{table}[t]
\centering
\footnotesize
\setlength{\tabcolsep}{3pt}
\setlength{\aboverulesep}{0.2ex}
\setlength{\belowrulesep}{0.3ex}
\caption{Label provenance in the corrected release.}
\label{tab:provenance}
\begin{tabular}{lrr}
\toprule
label and evidence & \bench{} & \prog{} \\
\midrule
faithful, manual relabel & 0 & 2 \\
faithful, no difference on tested instances & 3,591 & 1,794 \\
faithful, reference & 1,892 & 451 \\
faithful, semantics-preserving rewrite & 566 & 0 \\
unfaithful, manual relabel & 2 & 0 \\
unfaithful, SpecDB symbolic witness, replayed & 10 & 23 \\
unfaithful, audit replay & 2 & 4 \\
unfaithful, constructed instance & 21 & 127 \\
unfaithful, database instance & 3,766 & 2,763 \\
\bottomrule
\end{tabular}
\end{table}

%% file: tables/draft_joint_errors.tex
\begin{table*}[t]
\centering
\footnotesize
\setlength{\tabcolsep}{8pt}
\setlength{\aboverulesep}{0.2ex}
\setlength{\belowrulesep}{0.3ex}
\caption{End-to-end results for \sys{}. Cells give approvals\,/\,blocks by candidate label and contract match on tested instances.}
\label{tab:joint-errors}
\begin{tabular}{lrrrr}
\toprule
 & \multicolumn{2}{c}{\texttt{Qwen3.5-9B}} & \multicolumn{2}{c}{\texttt{gpt-6-luna}} \\
\cmidrule(lr){2-3}\cmidrule(lr){4-5}
request contract & \bench{} & \prog{} & \bench{} & \prog{} \\
\midrule
\multicolumn{5}{l}{\textbf{Faithful candidates}} \\
matches reference & 5,894\,/\,9 & 2,189\,/\,0 & 6,036\,/\,0 & 2,228\,/\,5 \\
differs from reference & 0\,/\,69 & 0\,/\,42 & 0\,/\,6 & 0\,/\,11 \\
no usable contract & 0\,/\,77 & 0\,/\,16 & 0\,/\,7 & 0\,/\,3 \\
\midrule
\multicolumn{5}{l}{\textbf{Unfaithful candidates}} \\
matches reference & 0\,/\,3,672 & 0\,/\,2,821 & 0\,/\,3,792 & 0\,/\,2,887 \\
differs from reference & 11\,/\,62 & 4\,/\,66 & 0\,/\,6 & 2\,/\,21 \\
no usable contract & 0\,/\,56 & 0\,/\,26 & 0\,/\,3 & 0\,/\,7 \\
\bottomrule
\end{tabular}
\end{table*}

%% file: figures/fig_stages.tex
\begin{figure*}[t]
\centering
\includegraphics[width=\textwidth]{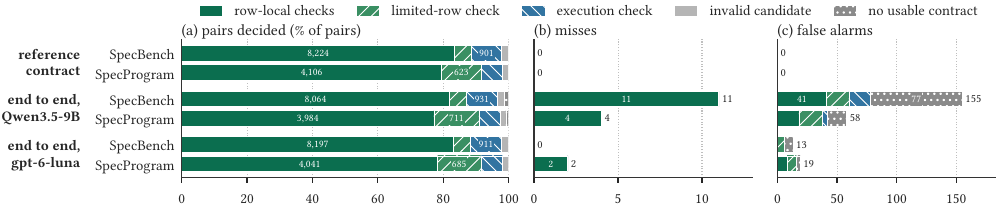}
\caption{\sys{}'s decisions, misses, and false alarms by check in the reference-contract and end-to-end settings.}
\Description{Three horizontal stacked bar charts sharing 6 rows: SpecBench and SpecProgram in the reference-contract setting and in the end-to-end setting with Qwen3.5-9B and gpt-6-luna. The first chart shows the share of pairs decided by the row-local checks, the limited-row check, and the execution check, and the share blocked because the candidate is invalid or the request has no usable contract; the other two show misses and false alarms split by the same groups. In the reference-contract setting the row-local checks decide 8,224 SpecBench and 4,106 SpecProgram pairs and the limited-row check 508 and 623.}
\label{fig:stages}
\end{figure*}

%% file: tables/draft_post_state.tex
\begin{table}[t]
\centering
\footnotesize
\setlength{\tabcolsep}{3pt}
\setlength{\aboverulesep}{0.2ex}
\setlength{\belowrulesep}{0.3ex}
\caption{Reference-contract results on the pairs VeriEQL decides (8,251 \bench{} and 4,501 \prog{} pairs), with median seconds per pair.}
\label{tab:post-state}
\begin{tabular}{lrrrr}
\toprule
 & \multicolumn{2}{c}{\bench{}} & \multicolumn{2}{c}{\prog{}} \\
\cmidrule(lr){2-3}\cmidrule(lr){4-5}
checker & results & time (s) & results & time (s) \\
\midrule
post-state VeriEQL & 292\,/\,0 & 0.78 & 73\,/\,0 & 0.85 \\
\sys{} & \textbf{0\,/\,0} & 0.02 & \textbf{0\,/\,0} & 0.06 \\
\bottomrule
\end{tabular}
\end{table}

%% file: tables/draft_majority_coverage.tex
\begin{table}[t]
\centering
\footnotesize
\setlength{\tabcolsep}{2pt}
\setlength{\aboverulesep}{0.2ex}
\setlength{\belowrulesep}{0.3ex}
\caption{End-to-end results for majority agreement with abstention. Parentheses give coverage.}
\label{tab:majority-coverage}
\begin{tabular}{@{}lrrrr@{}}
\toprule
 & \multicolumn{2}{c}{\bench{}} & \multicolumn{2}{c}{\prog{}} \\
\cmidrule(lr){2-3}\cmidrule(lr){4-5}
approve / block & Qwen3.5-9B & gpt-6-luna & Qwen3.5-9B & gpt-6-luna \\
\midrule
5 / 0 & 24\,/\,95 (93.2\%) & 14\,/\,28 (99.0\%) & 28\,/\,21 (91.7\%) & 32\,/\,6 (99.5\%) \\
4 / 1 & 29\,/\,152 (98.3\%) & 14\,/\,40 (99.7\%) & 31\,/\,61 (97.3\%) & 32\,/\,11 (99.9\%) \\
3 / 2 & 34\,/\,214 (100.0\%) & 15\,/\,42 (100.0\%) & 33\,/\,97 (100.0\%) & 32\,/\,16 (100.0\%) \\
\bottomrule
\end{tabular}
\end{table}

%% file: style/prompt-listing.tex
\ExplSyntaxOn
\tl_new:N \l__report_prompt_text_tl
\ior_new:N \l__report_prompt_input_ior
\iow_new:N \l__report_prompt_output_iow
\cs_new_protected:Npn \reportpromptwrite #1
  { \iow_now:Nn \l__report_prompt_output_iow {#1} }
\cs_new_protected:Npn \reportpromptprepare
  {
    \tl_clear:N \l__report_prompt_text_tl
    \ior_open:Nn \l__report_prompt_input_ior {\jobname.prompt.tmp}
    \ior_str_map_inline:Nn \l__report_prompt_input_ior
      { \tl_put_right:Nn \l__report_prompt_text_tl { ##1 ~ } }
    \ior_close:N \l__report_prompt_input_ior
    \regex_replace_all:nnN { \s+ } { \c{c_space_tl} }
      \l__report_prompt_text_tl
    \iow_open:Nn \l__report_prompt_output_iow {\jobname.prompt.listing}
    \iow_wrap:nnnN {\l__report_prompt_text_tl} { }
      {
        \int_set:Nn \l_iow_line_count_int
          {
            \fp_eval:n
              {
                floor(\dim_to_fp:n {\linewidth} /
                  \dim_to_fp:n {\fontcharwd\font`0}) - 1
              }
          }
      }
      \reportpromptwrite
    \iow_close:N \l__report_prompt_output_iow
  }
\ExplSyntaxOff

\newenvironment{reportprompt}[1]{%
  \VerbatimEnvironment
  \def\reportpromptcaption{#1}%
  \begin{VerbatimOut}{\jobname.prompt.tmp}%
}{%
  \end{VerbatimOut}%
  \begingroup\small\ttfamily\reportpromptprepare\endgroup
  \par\Needspace{6\baselineskip}%
  \lstinputlisting[caption={\reportpromptcaption},language={},
    keepspaces=false,showstringspaces=false,
    breakautoindent=false,breakindent=0pt]{\jobname.prompt.listing}%
}